\documentclass[preprint,12pt]{elsarticle}

\usepackage{float}
\usepackage[utf8]{inputenc}
\usepackage[T5]{fontenc}
\usepackage{xcolor}
\usepackage{caption}
\usepackage[justification=centering]{caption}
\usepackage{tabularx}
\usepackage{array}
\usepackage{booktabs} 
\usepackage{lscape}
\usepackage{orcidlink}

\usepackage{longtable}   
\usepackage{adjustbox}
\usepackage{multirow}
\usepackage{subcaption}
\usepackage{pdflscape}
\usepackage{amssymb}
\usepackage{amsmath}
\usepackage{graphicx}
\usepackage{hyperref}
\usepackage{makecell}

\journal{Nuclear Physics B}

\begin{document}

\begin{frontmatter}

\title{AVHB-Net: Hierarchical Cross-Modal Discrimination of Adjacent Feeding Intensity Levels for Precision Aquaculture}

\author{Van-Manh Tran}
\ead{manhtvde180090@fpt.edu.vn}

\author{Phi-Hung Hoang}
\ead{hunghpde180523@fpt.edu.vn}

\author{Nam-Thuan Trinh}
\ead{thuantnde180305@fpt.edu.vn}

\author{Thi-Thu-Hong Phan\corref{cor}\orcidlink{0000-0001-6880-3721}}
\ead{hongptt11@fe.edu.vn}

\cortext[cor]{Corresponding author}

\hypersetup{pdfauthor={Thi-Thu-Hong Phan}}

\affiliation{organization={AIT laboratory, Faculty of Artificial Intelligence, \\FPT University},
            addressline={Da Nang},
            postcode={550000}, 
            country={Vietnam}}

\begin{abstract}
Automated fish feeding intensity assessment (FFIA) is essential for optimizing feed utilization and preventing water quality degradation in precision aquaculture. However, existing audio-visual methods remain challenged by adjacent-class misclassification, the computational cost of 3D video backbones, and information loss in downsampled Mel-spectrograms. To address these challenges, we propose the Audio-Visual Hierarchical Boundary Network (AVHB-Net), an audio-visual framework designed to improve adjacent-class discrimination while accounting for edge deployment constraints. The acoustic branch extracts short-time Fourier transform (STFT) features from audio signals processed using TKEO-guided adaptive pre-emphasis at a sampling rate of 256 kHz, followed by a three-layer multilayer perceptron (MLP). The visual branch employs a ConvNeXt backbone to process two endpoint RGB frames augmented with gradient-based motion components and vorticity descriptors, avoiding 3D convolutions and external optical flow estimation. The two modalities are integrated through a hierarchical classification head comprising a binary feeding gate, pairwise intensity classifiers, and adaptive visual tie-breakers at the Weak–Medium and Medium–Strong boundaries. Evaluated on the AV-FFIA dataset (27,067 clips), AVHB-Net achieves 97.46\% accuracy on the holdout test set, reducing classification errors by 52.0\% and 69.1\% compared with the visual-only and acoustic-only baselines, respectively. Under five-fold cross-validation, it achieves 96.79 ± 0.42\% accuracy, with 5.386 M parameters and 1.701 GFLOPs. Deployment on an NVIDIA Jetson Orin Nano yields 96.14 ± 0.26\% accuracy and an end-to-end latency of 15.5 ms per 2-s window, including 3.47 ms for inference. These results demonstrate the potential of AVHB-Net to improve feeding intensity discrimination while enabling low-latency, on-device monitoring for precision aquaculture.

\end{abstract}  

\begin{keyword}
Fish feeding intensity assessment, Audio-visual fusion, Hierarchical classification, Adjacent-class discrimination, Motion-aware visual representation, Edge deployment
\end{keyword}

\end{frontmatter}

\section{Introduction}

Aquaculture has become the world's leading source of aquatic animal food. In 2022, global aquaculture production of aquatic animals surpassed that of capture fisheries for the first time~\citep{FAO2024}. As a key component of aquaculture production, feeding management directly affects production efficiency, operating costs, and water quality~\citep{Zhou2018, Li2020}. Inadequate feeding practices can lead to feed waste, water pollution, and reduced fish growth~\citep{Cui2022, Du2026}. Nevertheless, feeding decisions still rely largely on labor-intensive manual observations~\citep{Zhou2018, Cui2022} or automatic feeding systems that may not adequately reflect the actual feeding requirements of fish~\citep{Li2020}. Reliable automated fish feeding intensity assessment (FFIA) is therefore essential for supporting more precise and efficient aquaculture management.

Existing FFIA approaches predominantly rely on acoustic or visual sensing. Acoustic methods use hydrophones to capture feeding related sounds, making them suitable for monitoring under turbid or poorly illuminated conditions. The recorded signals are commonly transformed into Mel, cepstral, or other spectral representations and classified using CNNs, attention-enhanced backbones, or audio-language models~\citep{Cui2022, Du2023, Huang2025, Li2026, Yang2026}. Despite their ability to capture feeding-related acoustic activity, hydrophones provide limited information about fish school distribution and are susceptible to equipment noise~\citep{Du2023, Li2026}. Moreover, downsampling recordings before spectral analysis~\citep{Cui2022, Gu2025, Du2026} may suppress informative high-frequency feeding transients~\citep{Hoang2027}. 

Visual methods, in contrast, characterize fish aggregation, swimming activity, and water surface disturbances. Previous approaches range from image-based classifiers with attention modules or Transformer encoders~\citep{Zhou2019, Yang2021, Liu2024, Wang2026} to motion-aware architectures employing 3D convolutions, optical flow, or hybrid CNN--ViT--LSTM designs~\citep{Feng2022, Dong2024, Wei2025, Hu2026}. However, visual observations are sensitive to turbidity, uneven illumination, occlusion, and surface reflections~\citep{Yang2021, Wu2024, Han2025}, while computationally intensive video-processing architectures can hinder deployment on resource-constrained devices. These limitations suggest that neither modality alone provides a consistently sufficient basis for reliable FFIA across different observation conditions.

The complementary nature of acoustic and visual information has motivated the development of multimodal approaches to FFIA. Following the release of the AV-FFIA dataset~\citep{Cui2025}, several studies have explored different audio-visual fusion strategies, including bilinear pooling with reliability-aware weighting~\citep{Li2025}, audio-guided visual attention~\citep{Wang2025}, dynamic cross-modal interaction~\citep{Sha2026}, and teacher--student knowledge distillation~\citep{Du2026}. Beyond audio-visual fusion, complementary environmental information, such as dissolved oxygen measurements and water-surface fluctuations, has also been investigated to provide additional cues for characterizing fish feeding activity~\citep{Gu2025, Zhang2026a, Sha2026a}. These studies demonstrate the potential of multimodal sensing, while leaving room for further improvements in distinguishing feeding intensity levels.

Despite these advances, accurately distinguishing adjacent feeding intensity levels remains challenging. Misclassifications occur predominantly between adjacent classes, reflecting the ordinal nature of feeding behavior~\citep{Cui2022, Li2025, Gu2025, Du2026}. This difficulty is also evident in expert annotations, where discrepancies have been reported in cases involving the nuanced boundary between Weak and Medium feeding intensity levels~\citep{Hu2026}. However, conventional flat multi-class classifiers do not explicitly encode the ordinal relationships among intensity levels or allocate dedicated decision capacity to the Weak--Medium and Medium--Strong boundaries. Furthermore, experiments on the AV-FFIA dataset have demonstrated that visual-based classification substantially outperforms acoustic-based classification across all intensity levels~\citep{Hoang2027}. This finding highlights the value of visual information for distinguishing feeding intensity levels. Nevertheless, existing audio-visual fusion methods do not explicitly exploit visual cues to resolve ambiguous predictions between adjacent classes. In addition, practical edge deployment requires computationally efficient modality encoders that preserve informative acoustic and visual cues while limiting computational overhead. These gaps motivate a unified framework that combines hierarchical boundary-aware classification, adaptive visual tie-breaking, and computationally efficient modality encoding.

To address these challenges, this study proposes the Audio-Visual Hierarchical Boundary Network (AVHB-Net) for automated fish feeding intensity assessment. AVHB-Net integrates acoustic and visual cues within a hierarchical decision framework that adaptively leverages visual evidence to resolve ambiguous predictions between adjacent intensity levels, while accounting for the computational constraints of edge deployment.

The main contributions of this work are summarized as follows:
\begin{itemize}
   \item We propose AVHB-Net, an audio-visual framework for FFIA that separates feeding detection from intensity recognition through a hierarchical classification head comprising a binary feeding gate, pairwise boundaries, and a pairwise voting strategy.

  \item We introduce an adaptive visual tie-breaking mechanism for the Weak--Medium and Medium--Strong boundaries. The mechanism adaptively increases the contribution of visual evidence as the corresponding fused decision margin decreases, thereby helping resolve ambiguous predictions between adjacent intensity classes.

    \item We develop acoustic and visual encoders that integrate TKEO-guided adaptive pre-emphasis for processing audio at its native 256-kHz sampling rate and gradient-based motion components for capturing visual motion cues. This design avoids aggressive audio downsampling and the need for external optical flow computation.

   \item We evaluate AVHB-Net on the AV-FFIA dataset through comparisons with unimodal baselines, component-wise ablation studies, confusion matrix analysis, learning curves, and UMAP visualization of learned representations. We further evaluate its deployment on an NVIDIA Jetson Orin Nano using TensorRT, examining both classification performance and inference efficiency.
\end{itemize}

The rest of the paper is structured as follows. Section~\ref{sec:related_works} reviews acoustic, visual, and multimodal approaches to FFIA. Section~\ref{sec:methodology} describes the proposed AVHB-Net architecture and its training objectives. Section~\ref{sec:experiments} presents the dataset and experimental setup. Section~\ref{sec:results_discussion} reports and discusses the experimental results, including ablation studies, comparative evaluations, and edge deployment. Finally, Section~\ref{sec:conclusion} concludes the paper.

\section{Related works}\label{sec:related_works}

Existing studies on fish feeding intensity assessment (FFIA) can be broadly grouped into three categories: acoustic-based, vision-based, and multimodal approaches.

\subsection{Acoustic sensing of feeding activity}

Hydrophones capture underwater sounds associated with fish movements and pellet ingestion, enabling acoustic characterization of feeding activity independently of optical visibility. Early deep learning approaches transformed raw audio waveforms into two-dimensional spectrograms for CNN-based classification. For example, Cui et al.~\cite{Cui2022} employed Mel spectrograms and CNN6 on the AFFIA3K dataset. Subsequent studies focused on improving feature discrimination and robustness to background noise through attention mechanisms and architectural modifications. Du et al.~\cite{Du2023} and Huang et al.~\cite{Huang2025} incorporated attention modules, including SENet, CBAM, and SimAM, into MobileNetV3 and VGG16 backbones. Other approaches explored alternative acoustic representations and network designs: Iqbal et al.~\cite{Iqbal2024} combined multi-filtered Log-Mel spectrograms with a self-attentive involutional neural network (INN), while Li et al.~\cite{Li2026} integrated MFCCs with GhostConv and frequency--time attention to support edge deployment. Beyond conventional classification pipelines, Yang et al.~\cite{Yang2026} formulated FFIA as an audio instruction-following task using Qwen2.5-Omni-3B fine-tuned via low-rank adaptation (LoRA). More recently, Hoang et al.~\cite{Hoang2027} introduced TKEO-guided adaptive pre-emphasis and native 256~kHz short-time Fourier transform (STFT) features with conventional machine learning classifiers to emphasize high-frequency feeding transients, achieving better performance than previously reported deep learning models on the acoustic subset of AV-FFIA.

Despite these advances, acoustic-only approaches remain challenged by overlapping spectral characteristics among adjacent feeding intensity levels~\citep{Cui2022}. Background noise from aquaculture equipment can further obscure feeding-related acoustic patterns~\citep{Du2023, Li2026}. Moreover, acoustic signals provide limited spatial information about fish school distribution, making it difficult to distinguish neighboring intensity levels solely from sound.

\subsection{Visual observation of fish behavior}

Computer vision methods for FFIA encompass frame-level image classification, localization of feeding-related disturbances, and extraction of fish distribution and geometric descriptors. Early approaches focused on image-based classification, using near-infrared images and a LeNet-5-based CNN to classify feeding intensity~\citep{Zhou2019}. Subsequent studies explored attention mechanisms and Transformer architectures to enhance visual feature representation. Parallel position and channel attention were incorporated into EfficientNet-B2~\citep{Yang2021}, while CFFI-ViT combined a residual feature extraction module with a Vision Transformer (ViT) whose encoder was reduced from 12 to 4 blocks~\citep{Liu2024}. The FeedingMonitor framework further integrated motion-blur restoration with a Transformer-in-Transformer backbone and dynamic token sparsity~\citep{Wang2026}. Beyond image-level classification, feeding splashes were localized and classified using features derived from gray-level and gray-gradient co-occurrence matrices (GLCM and GGCM)~\citep{Wu2024}. Other studies extracted geometric and schooling descriptors through instance segmentation and contour extraction, including fish pixel area, inter-individual distance, body tilt, and Delaunay-based group dispersity~\citep{Han2025, Zhang2026}. These descriptors were subsequently used for feeding intensity estimation and classification with LightGBM and TabNet with a dynamic feature weighting layer (TabNet-DFWL), respectively.

Video-based methods extend visual analysis beyond individual frames by modeling motion patterns and temporal changes in feeding behavior. Three-dimensional global reasoning (3D-GloRe) units were incorporated into a 3D ResNet18 to model sequential video frames~\citep{Feng2022}. Other approaches fused predictions from three streams based on optical flow, binarized fish distribution images, and GLCM features~\citep{Dong2024}, or classified motion heatmaps derived from dense optical flow using a SENet-enhanced deep residual shrinkage network (DRSN-16)~\citep{Wei2025}. Parallel CNN and ViT streams were also combined with a long short-term memory (LSTM) network to capture spatial and temporal features~\citep{Hu2026}.

Visual observation remains susceptible to water turbidity, uneven illumination, fish occlusion, and surface splashing and reflections, which can obscure fish behavior~\citep{Yang2021, Wu2024, Han2025}. Furthermore, modeling motion and temporal dependencies through 3D convolutions~\citep{Feng2022}, multi-stream fusion~\citep{Dong2024}, dense optical flow~\citep{Wei2025}, and hybrid ViT--LSTM architectures~\citep{Hu2026} introduces additional computational overhead, potentially limiting deployment on resource-constrained edge devices.

\subsection{Multimodal and multi-sensor fusion}

Combining acoustic and visual observations has become a prevalent approach to multimodal FFIA. Cui et al.~\cite{Cui2025} established the large-scale AV-FFIA benchmark and proposed U-FFIA, a unified Transformer architecture incorporating simple pooling front-ends (SimPF), modality dropout, and knowledge distillation from pre-trained S3D and CNN10 teachers. Subsequent studies explored alternative cross-modal interaction strategies. Mul-SEResNet50~\citep{Yang2024} employs bilinear interaction fusion and temporal aggregation for fish behavior recognition, while ACAF-Net~\citep{Li2025} combines Mel spectrograms and S3D video features through low-rank bilinear pooling and adaptive attention. Wang et al.~\cite{Wang2025} introduced HGCM, which integrates audio-guided visual attention with BiLSTM--Transformer encoding, whereas LDMF~\citep{Sha2026} fuses CNN9 acoustic features with MCNN--PointNet fish density representations through a dynamic interaction fusion module. Other approaches have addressed cross-species adaptation through prototype-based hierarchical audio-visual class-incremental learning~\cite{Cui2025a} and deployment efficiency through heterogeneous multi-level knowledge distillation~\citep{Du2026}.

Multimodal integration has also expanded beyond audio-visual signals to include environmental and physical measurements. MMFINet~\cite{Gu2025} combines video and audio features with dissolved oxygen measurements encoded by a temporal convolutional network (TCN) through cross-attention. MAINet~\cite{Zhang2026a} processes images, audio, and water-wave signals from a floating accelerometer using a unified UniRepLKNet architecture and combines their outputs through evidential reasoning (ER) decision fusion. GR-Net~\citep{Sha2026a} aligns video and water-surface fluctuation features through gated cross-attention. In pond-based aquaculture, Karimanzira~\cite{Karimanzira2025} integrated optical flow, enhanced RGB images, a CLIP-based vision--language model (VLM), biomass, and water quality indicators for automated feed control.

Multimodal FFIA still faces challenges in efficient cross-modal integration and intensity discrimination. Combining computationally demanding video backbones, cross-modal attention, and additional physical sensors can increase deployment costs~\citep{Cui2025, Li2025, Gu2025, Du2026}. Moreover, Mel-based acoustic branches, often derived from downsampled recordings, may underrepresent high-frequency feeding transients~\citep{Gu2025, Du2026}. At the decision level, misclassifications frequently occur between adjacent feeding intensities~\citep{Li2025, Gu2025, Sha2026, Du2026}, and excessive reliance on a single modality can further contribute to errors~\citep{Wang2025}. These limitations motivate a fusion framework that explicitly exploits visual evidence to resolve ambiguous predictions at adjacent-class boundaries while accounting for the computational constraints of edge deployment.

\section{Methodology}\label{sec:methodology}

\subsection{Overview of the proposed framework}

This study proposes AVHB-Net, a multimodal framework that integrates audio and visual information for fish feeding intensity assessment (FFIA), as illustrated in Figure~\ref{fig:overview}. AVHB-Net addresses two challenges in multimodal FFIA: the high computational cost of 3D convolutions and dense attention mechanisms, along with the misclassification of adjacent feeding intensity classes. The framework comprises three main components:

\begin{enumerate}

\item \textbf{Acoustic branch:} To exploit the acoustic information captured during fish feeding, this study uses audio recordings sampled at a high frequency of 256~kHz. A TKEO-guided adaptive pre-emphasis step is first applied to the audio waveform, dynamically adjusting the high-pass filtering coefficient according to local signal activity. The pre-emphasized signal is then transformed into a log-magnitude short-time Fourier transform (STFT) spectrum, which is averaged over time and encoded by a lightweight multilayer perceptron (MLP) to obtain the acoustic embedding $\mathbf{f}_A$.

\item \textbf{Visual branch:} To capture motion information from video data while retaining compatibility with conventional 2D image-based architectures, the first and last frames of each 2-second clip are selected. Each frame is represented by six channels, comprising RGB information and three motion-related descriptors: the horizontal and vertical
gradient-based motion components ($u$ and $v$), and
vorticity ($\omega$). Both six-channel frames are independently encoded using a shared ConvNeXt-Tiny backbone. The resulting frame embeddings are then summed to obtain the visual embedding $\mathbf{f}_V$, integrating visual and motion information from both frames.

\item \textbf{Multimodal fusion and hierarchical boundary classification:} The acoustic and visual embeddings are added to form the multimodal

\begin{figure}[H]
    \centering
    \includegraphics[width=0.77\textwidth]{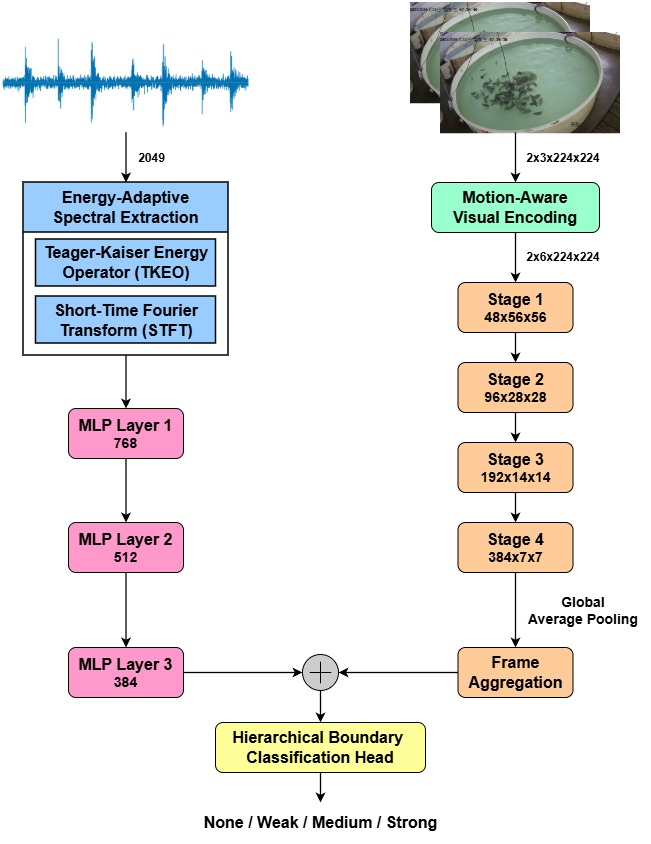}
    \caption{Overall architecture of the proposed AVHB-Net.}
    \label{fig:overview}
\end{figure}

representation $\mathbf{f}_F$. The proposed framework adopts a hierarchical classification strategy consisting of a binary feeding gate and pairwise boundary heads. The feeding gate first separates \textit{None} from feeding clips, while the pairwise boundary heads distinguish among \textit{Weak}, \textit{Medium}, and \textit{Strong}. For the adjacent boundaries $B_{12}$ and $B_{23}$, video-only heads provide additional visual evidence, with their contributions adaptively weighted according to the corresponding fused logits. The resulting pairwise probabilities are aggregated through pairwise voting and combined with the feeding gate to produce the final four-class probability distribution.

\end{enumerate}

The network is trained using a composite loss function that jointly supervises the final prediction, the feeding gate, the pairwise boundary classifiers, and the auxiliary unimodal classifiers. The following sections provide a detailed description of the proposed network architecture and its training objectives.

\subsection{Acoustic and visual representation}

The acoustic and visual modalities are processed to obtain complementary representations for fish feeding intensity assessment. The following subsections describe the corresponding feature extraction procedures.

\subsubsection{Energy-adaptive spectral feature extraction}

Underwater feeding sounds are highly non-stationary, with transient feeding events interleaved with background noise. To accommodate local signal variations, this study adopts a TKEO-guided adaptive pre-emphasis mechanism previously proposed and evaluated in~\citep{Hoang2027}. The mechanism adjusts the high-pass filtering coefficient according to local signal activity, characterized by the TKEO:
\begin{equation}
    \Psi_i[n] = x_i^2[n] - x_i[n-1]\,x_i[n+1].
    \label{eq:tkeo}
\end{equation}
Further details of the adaptive coefficient estimation are provided in~\citep{Hoang2027}. This mechanism is integrated into STFT-based feature extraction using audio recordings sampled at 256~kHz, which achieved the best acoustic classification performance in our previous experiments.

\begin{figure}[H]
    \centering
    \includegraphics[width=\linewidth]{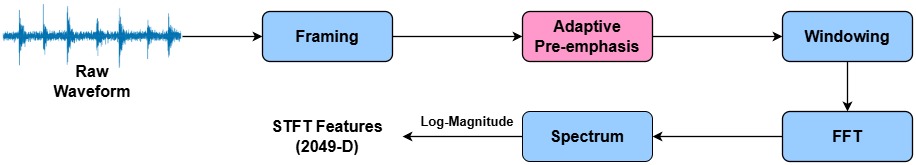}
    \caption{Acoustic feature extraction pipeline using TKEO-guided adaptive pre-emphasis and STFT.}
    \label{fig:STFT_feature_extraction}
\end{figure}

The pre-emphasized audio is transformed into log-magnitude STFT~\citep{Allen1977} spectra using a Hann window. This representation retains linear-frequency spectral details without Mel-filterbank integration, providing explicit representations of high-frequency components. The spectra are averaged across the $M$ frames to obtain the spectral feature vector:
\begin{equation}
    \mathbf{s} = \frac{1}{M}\sum_{i=1}^{M} S_i,
    \qquad \mathbf{s}\in\mathbb{R}^{K},
    \label{eq:spectral_vector}
\end{equation}
where $S_i$ denotes the log-magnitude STFT spectrum of the $i$-th frame and $K=N/2+1$ is the number of frequency bins. With a frame length of $N=4096$, the resulting vector contains 2049 frequency bins and is fed into the acoustic branch, as illustrated in Figure~\ref{fig:STFT_feature_extraction}.

\subsubsection{Early motion-aware visual encoding}

Fish feeding intensity is reflected not only in the spatial appearance of the fish school but also in its motion patterns. Following our previous study~\citep{Hoang2026}, the first and last frames of each video clip are selected as two temporally separated observations, since this configuration outperformed single-frame inputs, while incorporating additional intermediate frames did not consistently improve performance. However, RGB information alone does not explicitly represent the motion occurring between these observations. To address this limitation, we introduce motion descriptors derived from spatial and temporal intensity gradients and integrate them directly into the RGB representation. This early motion-aware encoding produces six-channel inputs that can be processed by a conventional 2D convolutional backbone.

Given a video clip containing $T$ frames, its visual sequence is defined as
\begin{equation}
    V = \{I_0, I_1, \ldots, I_{T-1}\},
    \label{eq:video_sequence}
\end{equation}
where $I_t \in \mathbb{R}^{3 \times H \times W}$ denotes the RGB frame at time step $t$. Following Hoang et al.~\cite{Hoang2026}, the endpoint frames $I_0$ and $I_{T-1}$ are selected for motion-aware representation. Each frame is first converted into a grayscale intensity map:
\begin{equation}
    L_t = 0.299\, I_t^{R} + 0.587\, I_t^{G} + 0.114\, I_t^{B}, \quad t \in \{0, T-1\},
    \label{eq:grayscale}
\end{equation}
where $I_t^{R}$, $I_t^{G}$, and $I_t^{B}$ denote the red, green, and blue channels, respectively.

To estimate motion between the two endpoint frames, spatial gradients are computed using Sobel operators, while the temporal gradient is obtained from their intensity difference:
\begin{equation}
    L_{x,t} = S_x * L_t, \quad
    L_{y,t} = S_y * L_t, \quad
    L_{\tau} = L_{T-1} - L_0,
    \label{eq:gradients}
\end{equation}
where the Sobel kernels are defined as
\begin{equation}
    S_x = \frac{1}{8}
    \begin{bmatrix}
        -1 & 0 & 1 \\
        -2 & 0 & 2 \\
        -1 & 0 & 1
    \end{bmatrix}, \quad
    S_y = S_x^{\top},
    \label{eq:sobel}
\end{equation}
and $*$ denotes 2D convolution. Under the brightness constancy assumption, the horizontal and vertical motion components satisfy the  optical flow constraint:
\begin{equation}
    L_{x,t}\,u_t + L_{y,t}\,v_t + L_{\tau} = 0.
    \label{eq:brightness_constancy}
\end{equation}
Since this constraint provides a single equation for two unknowns, a minimum-norm solution is adopted to estimate the motion components along the spatial intensity gradient~\citep{Horn1981}:
\begin{equation}
    u_t = \tanh\!\left( \gamma_f \frac{-L_{x,t} L_{\tau}}{L_{x,t}^2 + L_{y,t}^2 + \epsilon} \right), \quad
    v_t = \tanh\!\left( \gamma_f \frac{-L_{y,t} L_{\tau}}{L_{x,t}^2 + L_{y,t}^2 + \epsilon} \right),
    \label{eq:gradient_based_motion}
\end{equation}
where $u_t$ and $v_t$ denote the horizontal and vertical motion components, respectively. The parameter $\epsilon = 10^{-4}$ ensures numerical stability, while $\gamma_f = 2$ controls the scaling of the estimated components. The hyperbolic tangent function performs nonlinear range normalization, constraining both components to $[-1,1]$ before concatenation with the RGB channels.

In addition to translational motion components, vorticity is computed to characterize local rotational patterns in the estimated motion field~\citep{Ali2010}:
\begin{equation}
    \omega_t = \tanh\!\left( \gamma_{\omega} \left( \frac{\partial v_t}{\partial x} - \frac{\partial u_t}{\partial y} \right) \right),
    \label{eq:vorticity}
\end{equation}
where the spatial derivatives are approximated using the Sobel operators $S_x$ and $S_y$, and $\gamma_{\omega} = 4$ controls the scaling of the vorticity response. The hyperbolic tangent function similarly performs nonlinear range normalization, constraining the vorticity values to $[-1,1]$ for consistency with the other motion-related channels.

Finally, the motion descriptors are concatenated with their corresponding RGB frames along the channel dimension to form the motion-aware visual representations:
\begin{equation}
    X_t = \mathrm{Concat}_c\left( I_t, u_t, v_t, \omega_t \right),
    \quad X_t \in \mathbb{R}^{6 \times H \times W},
    \quad t \in \{0, T-1\}.
    \label{eq:six_channel}
\end{equation}
Each representation thus comprises three RGB channels, two motion components, and one vorticity channel. The resulting endpoint representations, $X_0$ and $X_{T-1}$, are subsequently encoded by the shared ConvNeXt-Tiny backbone in the visual branch.

\subsection{Architecture of the proposed AVHB-Net}

As illustrated in Figure~\ref{fig:overview}, AVHB-Net consists of two modality-specific branches followed by a fusion and classification stage. The acoustic branch maps the energy-adaptive spectral feature vector to an acoustic embedding $\mathbf{f}_A \in \mathbb{R}^{384}$, while the visual branch encodes the motion-aware inputs of the first and last frames into a visual embedding $\mathbf{f}_V \in \mathbb{R}^{384}$. Both embeddings share the same dimensionality, allowing them to be directly fused and passed to the hierarchical boundary classification head, as detailed in the following subsections.

\subsubsection{Acoustic branch}

\begin{figure}[H]
    \centering
    \includegraphics[width=\linewidth]{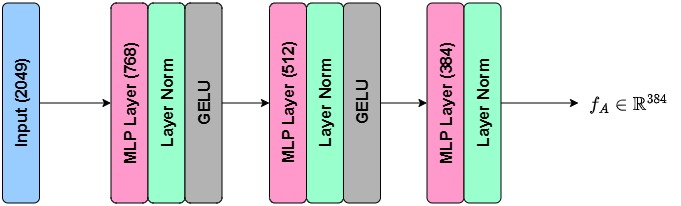}
    \caption{Architecture of the MLP acoustic branch.}
    \label{fig:acoustic_branch}
\end{figure}

The acoustic branch employs a three-layer multilayer perceptron (MLP) to transform the spectral feature vector $\mathbf{s} \in \mathbb{R}^{2049}$ into a 384-dimensional acoustic embedding. As illustrated in Figure~\ref{fig:acoustic_branch}, the MLP follows the configuration $2049 \rightarrow 768 \rightarrow 512 \rightarrow 384$. Each layer applies a linear projection followed by layer normalization (LN) and GELU activation, except for the final layer, which uses LN without an additional activation. The resulting embedding $\mathbf{f}_A \in \mathbb{R}^{384}$ is then used for multimodal fusion.

All linear weights are initialized using Xavier uniform initialization, with biases set to zero.

\subsubsection{Visual branch}

\begin{figure}[H]
    \centering
    \includegraphics[width=\linewidth]{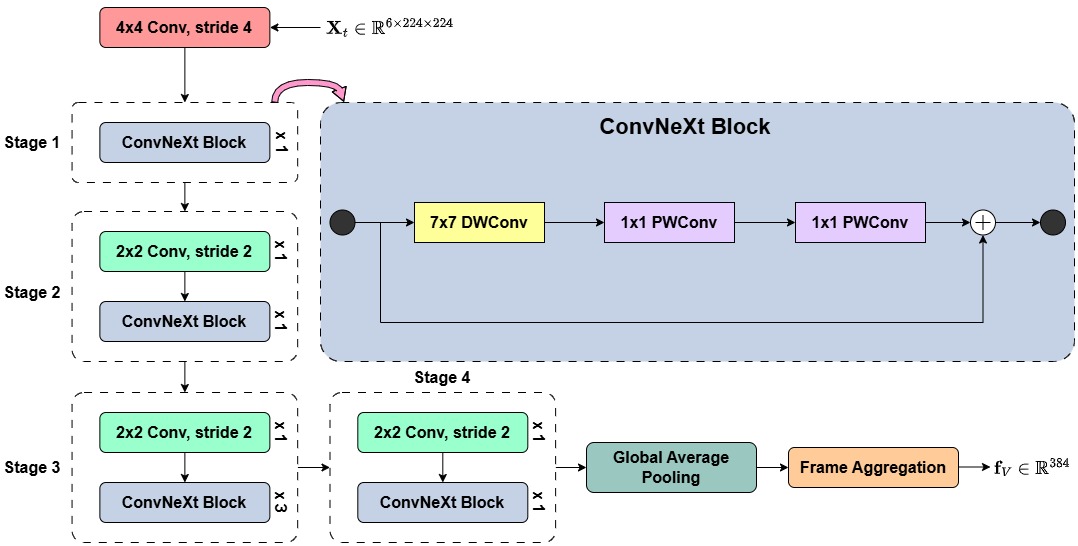}
    \caption{Architecture of the compact ConvNeXt visual backbone.}
    \label{fig:compact_convnext_architecture}
\end{figure}

The visual branch adopts a ConvNeXt-Tiny backbone~\citep{Liu2022}, redesigned to reduce the parameter count while retaining its hierarchical four-stage structure, as illustrated in Figure~\ref{fig:compact_convnext_architecture}. The two motion-aware frame representations $\mathbf{X}_t \in \mathbb{R}^{6 \times 224 \times 224}$, $t \in \{1,2\}$, are processed independently using the same backbone with shared weights. Compared with the original ConvNeXt-Tiny, the proposed backbone introduces two modifications: the channel dimensions are halved from [96, 192, 384, 768] to [48, 96, 192, 384], and the stage depths are reduced from [3, 3, 9, 3] to [1, 1, 3, 1], respectively.

The backbone starts with a $4 \times 4$ convolution with a stride of 4, projecting the six input channels into 48 feature channels. The four subsequent stages progressively extract hierarchical features using 1, 1, 3, and 1 ConvNeXt blocks, respectively. Between consecutive stages, a $2 \times 2$ convolution with a stride of 2 halves the spatial resolution and doubles the channel dimension, yielding feature maps of sizes $96 \times 28 \times 28$, $192 \times 14 \times 14$, and $384 \times 7 \times 7$. Each ConvNeXt block comprises a $7 \times 7$ depthwise convolution and two $1 \times 1$ pointwise convolutions, with a residual connection.

After the final stage, global average pooling (GAP) and layer normalization (LN) produce a 384-dimensional frame representation $\mathbf{v}_t$. The two frame representations are aggregated through element-wise summation to obtain the visual embedding:
\begin{equation}
\mathbf{f}_V = \mathbf{v}_1 + \mathbf{v}_2,
\quad \mathbf{f}_V \in \mathbb{R}^{384}.
\end{equation}
This embedding is then used for subsequent multimodal fusion.

\subsubsection{Multimodal fusion and hierarchical boundary classification}

The acoustic embedding $\mathbf{f}_A$ and the visual embedding $\mathbf{f}_V$ have the same dimensionality and are fused through element-wise addition followed by layer normalization:

\begin{equation}
    \mathbf{f}_F = \mathrm{LN}\left(\mathbf{f}_A + \mathbf{f}_V\right).
\end{equation}

\begin{figure}[H]
    \centering
    \includegraphics[width=\linewidth]{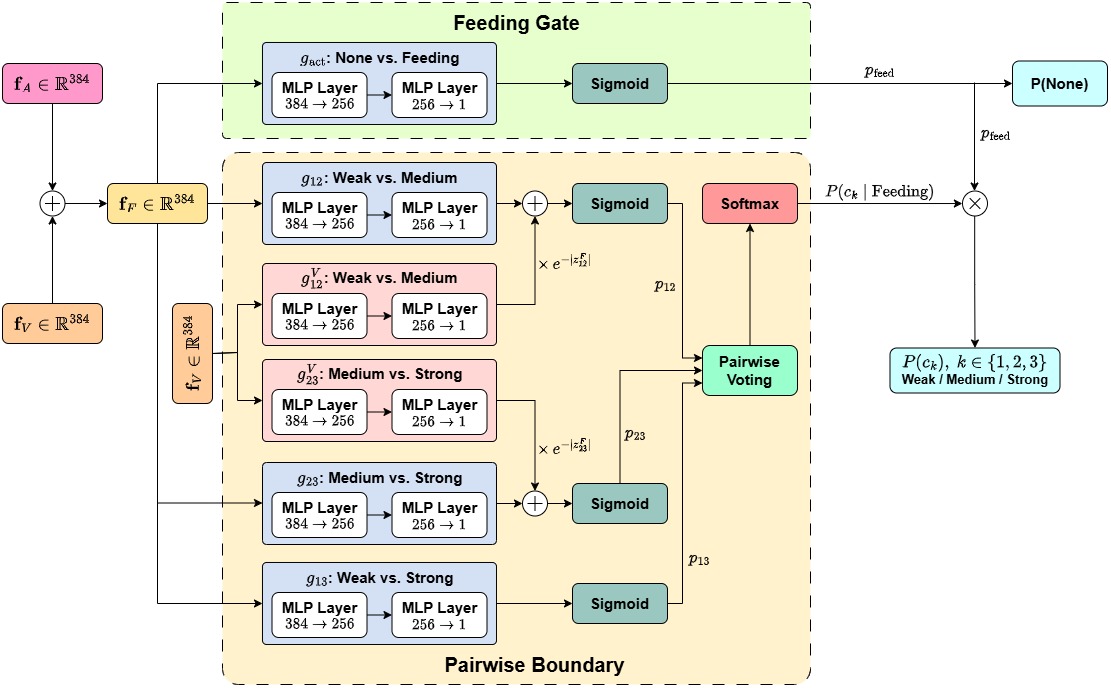}
    \caption{Architecture of the multimodal fusion and hierarchical boundary classification head in AVHB-Net.}
    \label{fig:hierarchical_boundary_head}
\end{figure}

The fused representation $\mathbf{f}_F$ is fed into a hierarchical classification module comprising two stages, as illustrated in Figure~\ref{fig:hierarchical_boundary_head}. The feeding gate first determines whether feeding occurs, while the pairwise boundary stage distinguishes among the Weak, Medium, and Strong intensity classes. Each head $g(\cdot)$ in both stages is implemented as a two-layer MLP that outputs a scalar logit.

\textbf{Feeding gate.} The head $g_{\mathrm{act}}$ distinguishes between None and Feeding:
\begin{equation}
    p_{\mathrm{feed}} = \sigma\left(g_{\mathrm{act}}(\mathbf{f}_F)\right), \qquad P(\mathrm{None}) = 1 - p_{\mathrm{feed}},
\end{equation}
where $\sigma(\cdot)$ denotes the sigmoid function and $p_{\mathrm{feed}}$ is the probability that feeding occurs in the input clip.

\textbf{Pairwise boundary.} Let $c_1$, $c_2$, and $c_3$ denote Weak, Medium, and Strong, respectively. Each pair $(i,j) \in \{(1,2), (2,3), (1,3)\}$ defines a boundary $B_{ij}$ modeled by a fused head $g_{ij}$, which produces the logit $z^{F}_{ij} = g_{ij}(\mathbf{f}_F)$. Since adjacent intensity classes are more prone to misclassification, the two adjacent boundaries $B_{12}$ and $B_{23}$ are additionally supported by video-only heads $g^{V}_{12}$ and $g^{V}_{23}$, producing logits $z^{V}_{ij} = g^{V}_{ij}(\mathbf{f}_V)$. The video logits are incorporated into the corresponding fused logits through an adaptive weighting scheme:
\begin{equation}
    z_{ij} = z^{F}_{ij} + e^{-|z^{F}_{ij}|}\, z^{V}_{ij}, \qquad (i,j) \in \{(1,2), (2,3)\},
\end{equation}
while $z_{13} = z^{F}_{13}$. The weight approaches one when the absolute fused logit is close to zero and decreases exponentially as its magnitude increases. Consequently, visual evidence has a greater influence on pairwise decisions when the fused prediction is less decisive. The pairwise probability $p_{ij} = \sigma(z_{ij})$ represents the probability that a sample belongs to class $c_i$.

\textbf{Pairwise voting.} The three pairwise probabilities are aggregated to compute a voting score for each intensity class:
\begin{equation}
\begin{aligned}
    s_1 &= p_{12} + p_{13}, \\
    s_2 &= (1 - p_{12}) + p_{23}, \\
    s_3 &= (1 - p_{13}) + (1 - p_{23}),
\end{aligned}
\end{equation}
where each class accumulates the probabilities of winning its two pairwise comparisons. The conditional class probabilities are obtained by applying softmax to the voting scores and are then combined with the feeding gate:
\begin{equation}
    P(c_k \mid \mathrm{Feeding}) = \frac{\exp(s_k)}{\sum_{m=1}^{3} \exp(s_m)}, \qquad
    P(c_k) = p_{\mathrm{feed}}\, P(c_k \mid \mathrm{Feeding}), \quad k \in \{1,2,3\}.
\end{equation}
The probability of the None class is given by $P(\mathrm{None}) = 1 - p_{\mathrm{feed}}$. Together, these probabilities form the final four-class probability distribution.

\subsubsection{Loss functions}

AVHB-Net is trained end-to-end using a composite loss that supervises the final prediction, the hierarchical decision head, and both unimodal branches. Let $y_n$ denote the ground-truth label of the $n$-th clip and $\mathcal{N}$ the set of clips in a mini-batch.

\textbf{Classification loss.} The final four-class prediction is supervised using cross-entropy:
\begin{equation}
    \mathcal{L}_{\mathrm{cls}} = -\frac{1}{|\mathcal{N}|} \sum_{n \in \mathcal{N}} \log P(y_n),
\end{equation}
where $P(y_n)$ denotes the predicted probability assigned to the ground-truth class.

\textbf{Feeding gate loss.} The feeding gate is supervised using binary cross-entropy (BCE) applied to $p_{\mathrm{feed}}$, with a target of 0 for None and 1 for Weak, Medium, and Strong.

\textbf{Pairwise boundary loss.} Each boundary $B_{ij}$ is supervised using clips belonging to either $c_i$ or $c_j$. Let $\mathcal{N}_{ij} \subset \mathcal{N}$ denote the subset of these clips. The BCE loss is computed using $p_{ij}$:
\begin{equation}
    \mathcal{L}_{ij} = -\frac{1}{|\mathcal{N}_{ij}|} \sum_{n \in \mathcal{N}_{ij}} \left[ t_n \log p_{ij,n} + (1 - t_n) \log (1 - p_{ij,n}) \right],
\end{equation}
where $t_n = 1$ if $y_n = c_i$ and $t_n = 0$ if $y_n = c_j$. Since $p_{12}$ and $p_{23}$ are computed from the combined logits $z_{12}$ and $z_{23}$, the corresponding boundary losses also optimize the video-only heads $g^{V}_{12}$ and $g^{V}_{23}$. The three boundary losses are combined as:
\begin{equation}
    \mathcal{L}_{\mathrm{pair}} =
    \alpha \mathcal{L}_{12}
    + \beta \mathcal{L}_{23}
    + \gamma \mathcal{L}_{13},
\end{equation}
where $\alpha$, $\beta$, and $\gamma$ are non-negative weighting coefficients satisfying $\alpha+\beta+\gamma=1$. Since adjacent intensity classes are more prone to misclassification, larger weights are assigned to the adjacent boundaries. In this study, $\alpha=\beta=0.4$ and $\gamma=0.2$.

\textbf{Hierarchical boundary loss.} The feeding gate loss and pairwise boundary loss are combined to supervise the two-stage classification module:
\begin{equation}
    \mathcal{L}_{\mathrm{hb}} = \mathcal{L}_{\mathrm{gate}} + \mathcal{L}_{\mathrm{pair}}.
\end{equation}

\textbf{Auxiliary unimodal loss.} Two auxiliary linear classifiers, $h_A$ and $h_V$, are attached to the acoustic and visual embeddings $\mathbf{f}_A$ and $\mathbf{f}_V$, respectively, to predict the four classes. Their cross-entropy losses are denoted by $\mathcal{L}^{A}_{\mathrm{aux}}$ and $\mathcal{L}^{V}_{\mathrm{aux}}$. The combined auxiliary loss is:
\begin{equation}
    \mathcal{L}_{\mathrm{aux}} =
    \mathcal{L}^{A}_{\mathrm{aux}} + \mathcal{L}^{V}_{\mathrm{aux}}.
\end{equation}
These classifiers provide auxiliary supervision during training and are not used for the final prediction.

The total loss is defined as:
\begin{equation}
    \mathcal{L} =
    \mathcal{L}_{\mathrm{cls}}
    + \lambda_{\mathrm{hb}}\,\mathcal{L}_{\mathrm{hb}}
    + \lambda_{\mathrm{aux}}\,\mathcal{L}_{\mathrm{aux}},
    \label{eq:total_loss}
\end{equation}
where $\lambda_{\mathrm{hb}}$ and $\lambda_{\mathrm{aux}}$ control the contributions of the hierarchical boundary loss and auxiliary unimodal loss, respectively.

\section{Experiments}\label{sec:experiments}

\subsection{Data description}

The AV-FFIA dataset~\citep{Cui2025} comprises 27,067 synchronized audio-visual clips of spotted knifejaw (\textit{Oplegnathus punctatus}), annotated into four feeding intensity classes: None (4,871), Weak (7,979), Medium (6,640), and Strong (7,577). Data were collected in an indoor recirculating aquaculture system in Yantai, Shandong Province, China. The fish, weighing approximately 150~g each, were reared in a circular tank measuring 3.0~m in diameter and 0.75~m in depth.

\begin{figure}[H]
    \centering

    \begin{subfigure}[b]{0.243\textwidth}
        \centering
        \includegraphics[width=\textwidth]{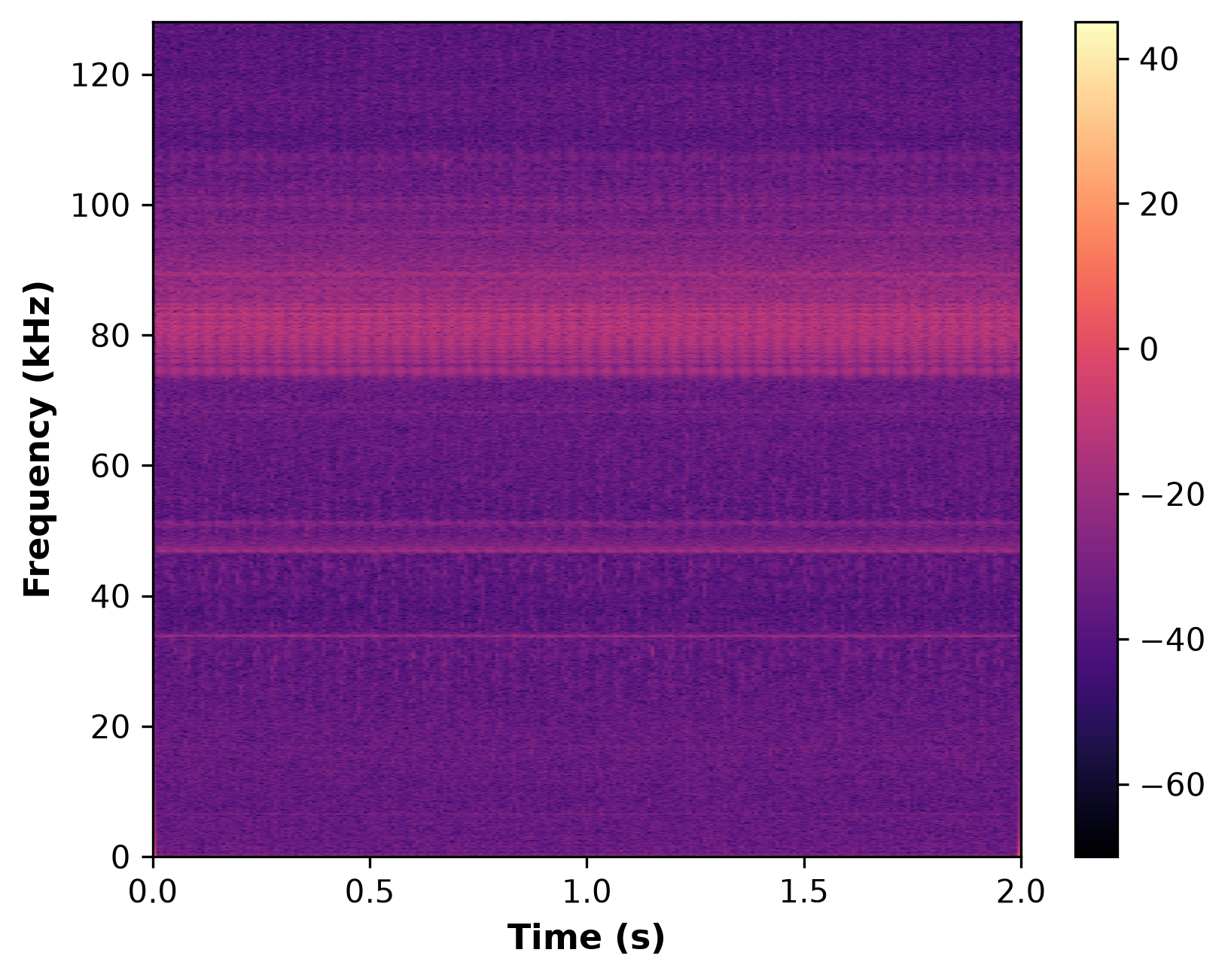}
        \caption{None}
        \label{fig:stft_none}
    \end{subfigure}
    \hfill
    \begin{subfigure}[b]{0.243\textwidth}
        \centering
        \includegraphics[width=\textwidth]{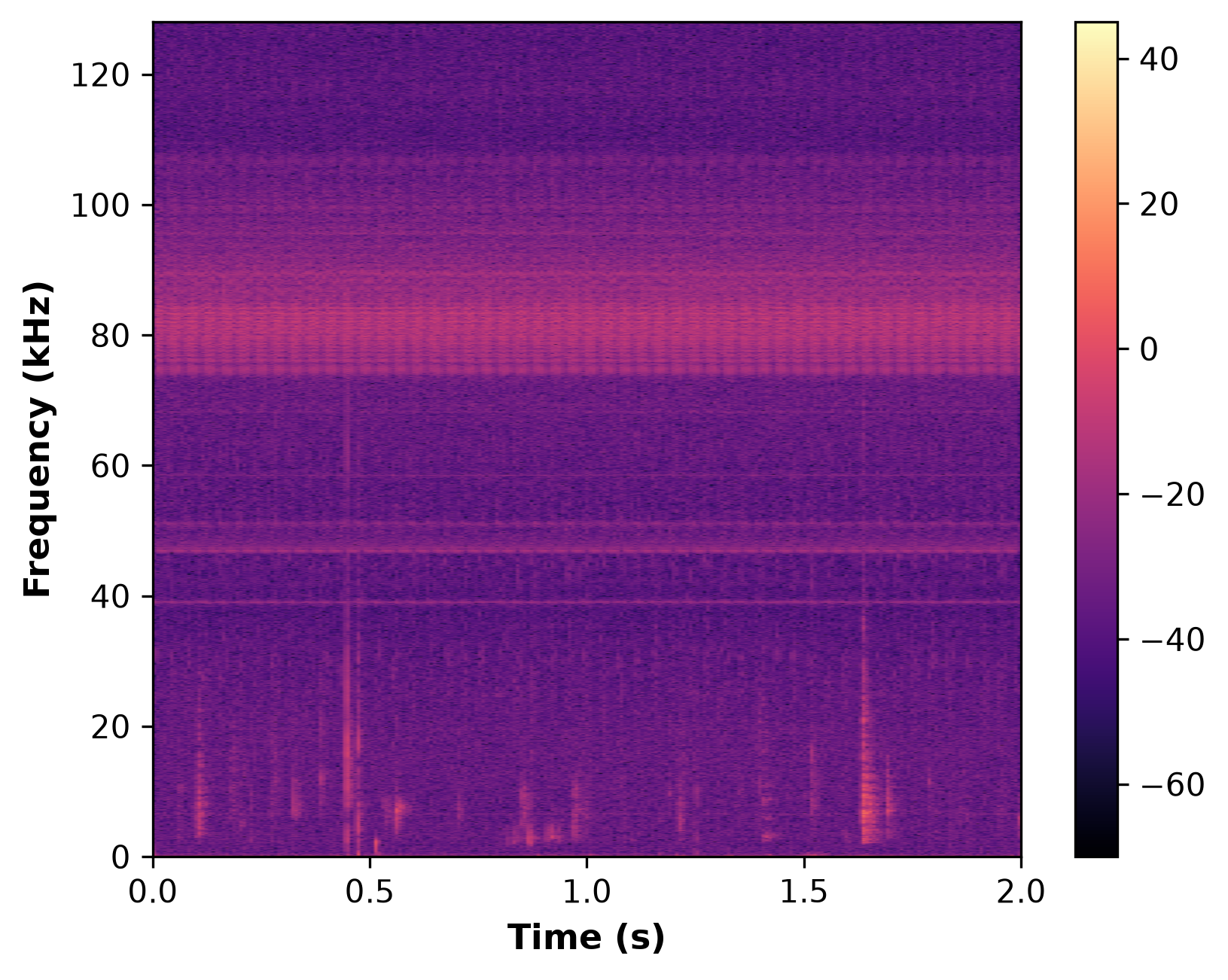}
        \caption{Weak}
        \label{fig:stft_weak}
    \end{subfigure}
    \hfill
    \begin{subfigure}[b]{0.243\textwidth}
        \centering
        \includegraphics[width=\textwidth]{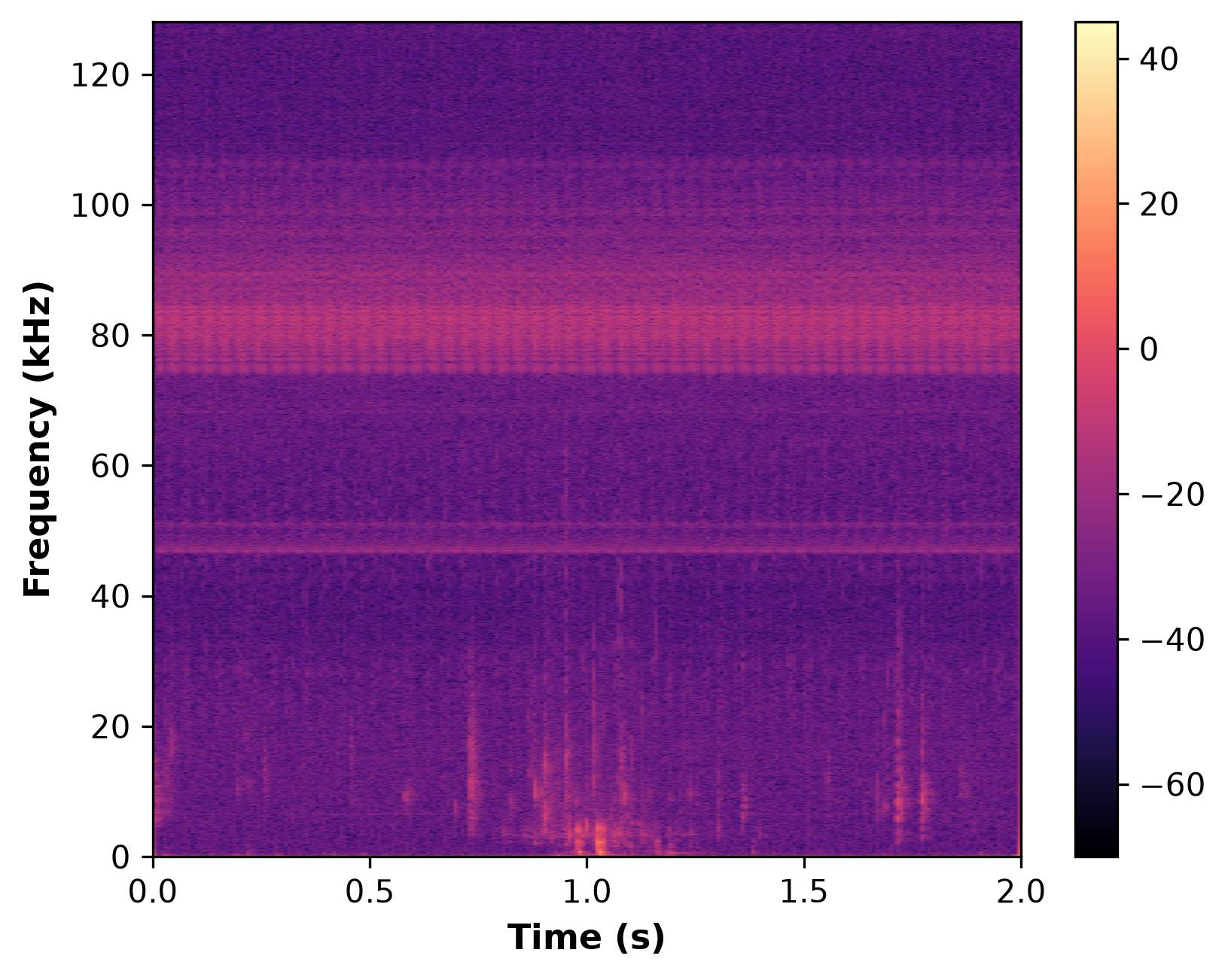}
        \caption{Medium}
        \label{fig:stft_medium}
    \end{subfigure}
    \hfill
    \begin{subfigure}[b]{0.243\textwidth}
        \centering
        \includegraphics[width=\textwidth]{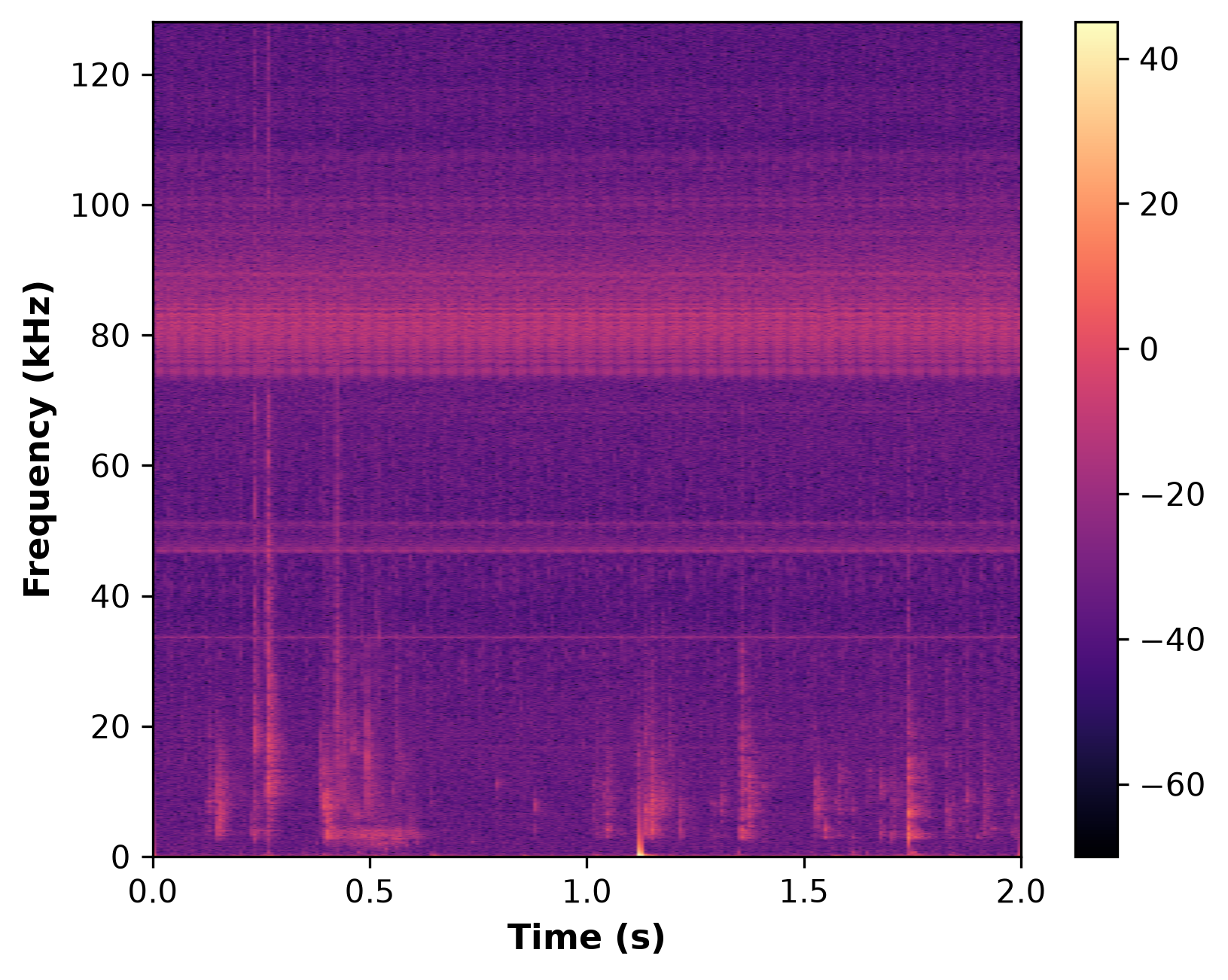}
        \caption{Strong}
        \label{fig:stft_strong}
    \end{subfigure}

    \caption{Examples of STFT spectrograms of 2-s audio clips for each feeding intensity class.}
    \label{fig:spectrograms}
\end{figure}

\begin{figure}[H]
    \centering

    \begin{subfigure}[b]{0.243\textwidth}
        \centering
        \includegraphics[width=\textwidth]{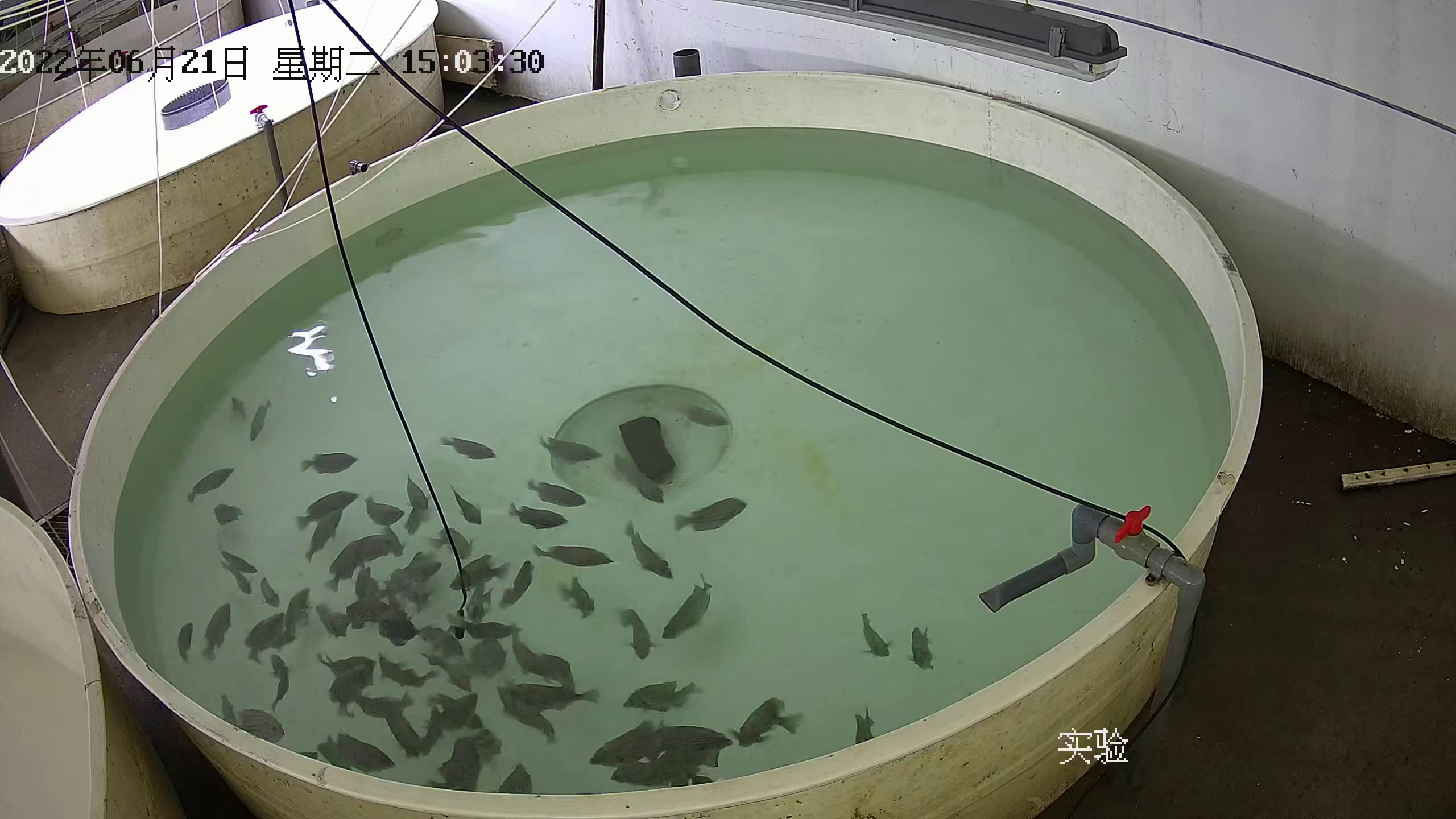}
        \caption{None}
        \label{fig:visual_none}
    \end{subfigure}
    \hfill
    \begin{subfigure}[b]{0.243\textwidth}
        \centering
        \includegraphics[width=\textwidth]{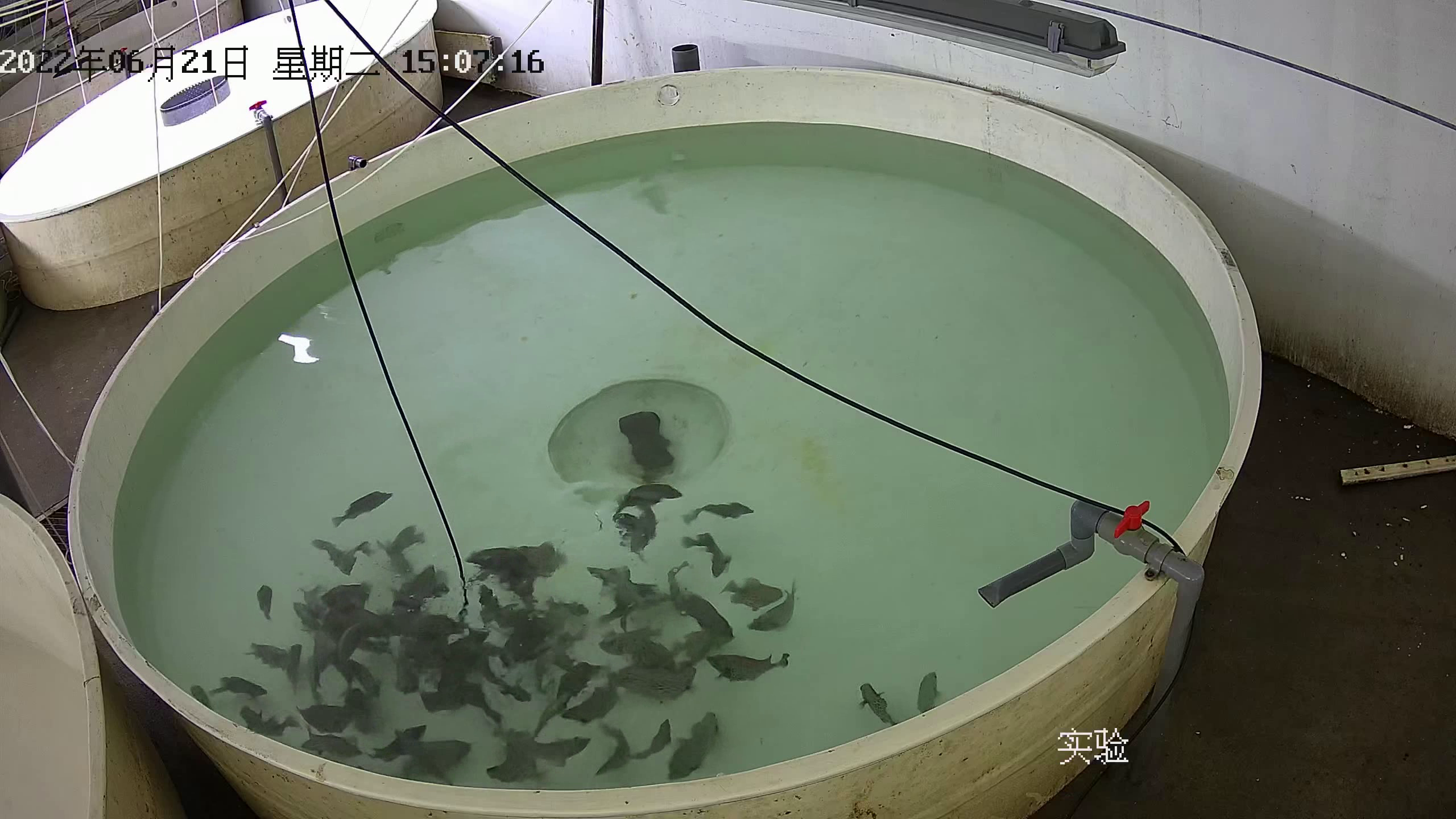}
        \caption{Weak}
        \label{fig:visual_weak}
    \end{subfigure}
    \hfill
    \begin{subfigure}[b]{0.243\textwidth}
        \centering
        \includegraphics[width=\textwidth]{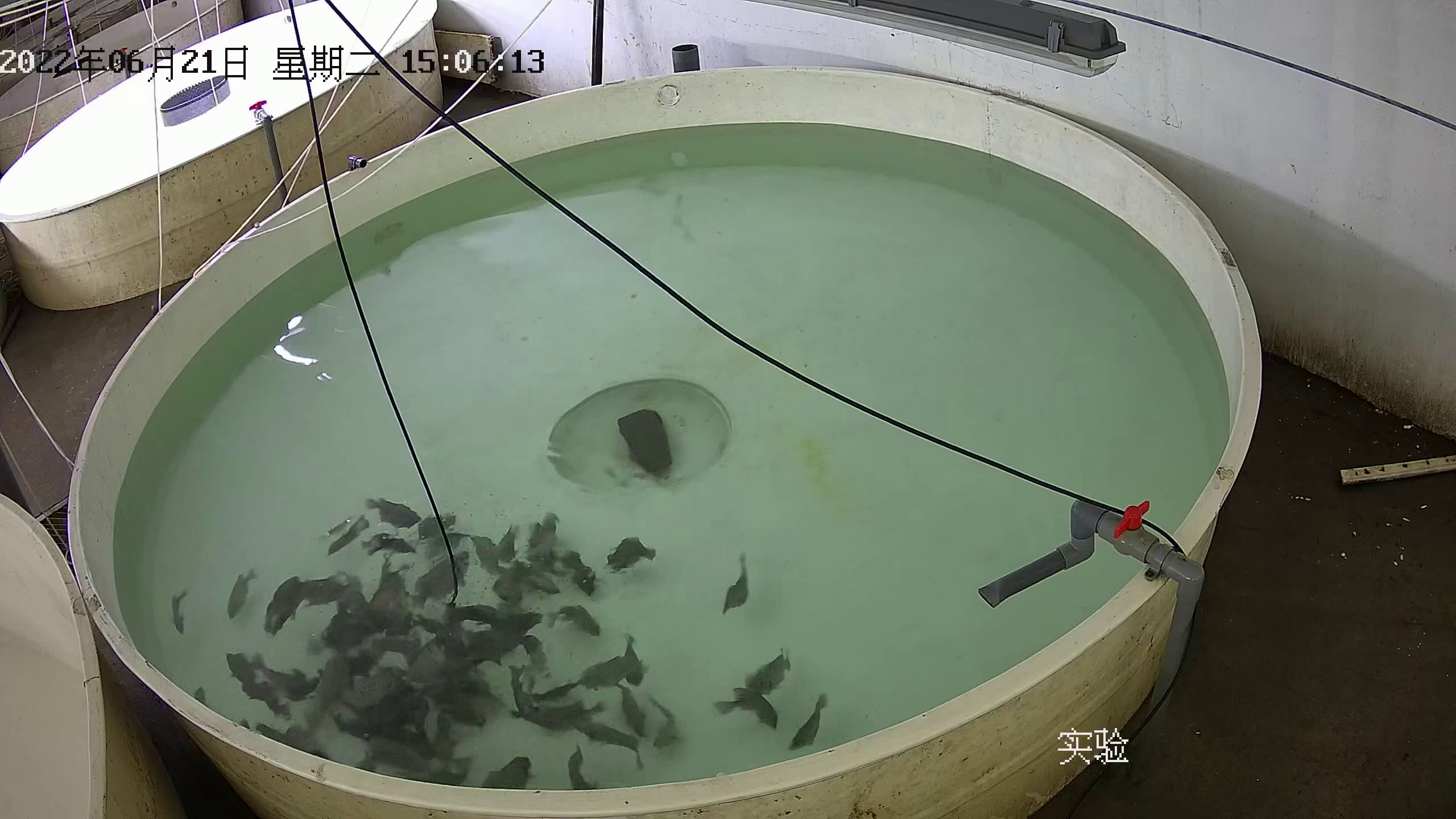}
        \caption{Medium}
        \label{fig:visual_medium}
    \end{subfigure}
    \hfill
    \begin{subfigure}[b]{0.243\textwidth}
        \centering
        \includegraphics[width=\textwidth]{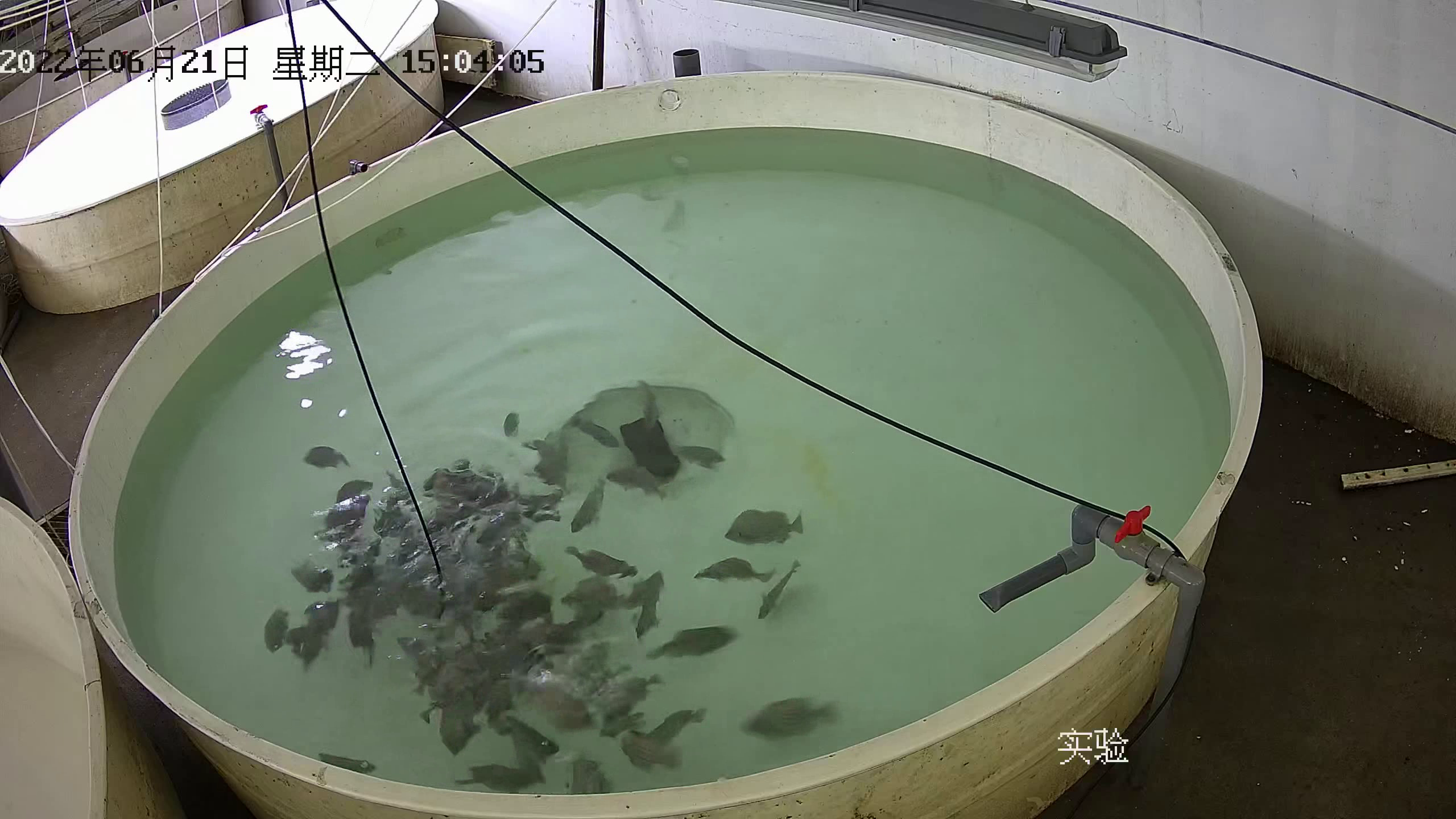}
        \caption{Strong}
        \label{fig:visual_strong}
    \end{subfigure}

    \caption{Examples of video frames for each feeding intensity class.}
    \label{fig:frames}
\end{figure}

Video recordings were acquired at 25 fps and a resolution of $1920 \times 1080$ using a Hikvision DS-2CD2T87E(D)WD-L camera positioned approximately 2~m above the water surface. Synchronized underwater audio was captured using an LST-DH01 hydrophone at a sampling rate of 256~kHz. Each clip lasts 2 seconds and contains 50 video frames with the corresponding audio segment. Figure~\ref{fig:spectrograms} and Figure~\ref{fig:frames} show representative STFT spectrograms and video frames from the four classes.

\subsection{Evaluation protocol}

The AV-FFIA dataset consists of synchronized 2-second audio-visual clips, each containing 50 video frames and the corresponding audio segment. This study follows the original data partitioning strategy and split ratios established by the dataset authors~\citep{Cui2025}. Specifically, 700 clips per class are assigned to each of the validation and test sets, while the remaining clips are used for training. This holdout protocol is retained for model development, selection, and ablation studies. The resulting data distribution is reported in Table~\ref{tab:av_ffia_distribution}.

\begin{table}[H]
\centering
\caption{Data distribution under the holdout protocol.}
\label{tab:av_ffia_distribution}
\renewcommand{\arraystretch}{1.2}
\scalebox{0.85}{
\begin{tabular}{|l|c|c|c|c|}
\hline
\textbf{Classes} & \textbf{Train} & \textbf{Validation} & \textbf{Test} & \textbf{Total} \\
\hline
None   & 3,471 & 700 & 700 & 4,871 \\
Weak   & 6,579 & 700 & 700 & 7,979 \\
Medium & 5,240 & 700 & 700 & 6,640 \\
Strong & 6,177 & 700 & 700 & 7,577 \\
\hline
\textbf{Total} & \textbf{21,467} & \textbf{2,800} & \textbf{2,800} & \textbf{27,067} \\
\hline
\end{tabular}
}
\end{table}

In addition, five-fold cross-validation is performed on the complete dataset to assess the stability of the final AVHB-Net configuration across different data partitions. The dataset is divided into five folds, with each fold serving as the test set once and the remaining four folds used for training. Performance is reported as the mean $\pm$ standard deviation across the five test folds.

\subsection{Experimental setting}

All experiments were conducted on an NVIDIA RTX PRO 6000 Blackwell GPU. A fixed random seed of 42 was used for model initialization and training to ensure reproducibility. Classification performance was evaluated using four standard metrics: accuracy (\%), macro-averaged precision (\%), macro-averaged recall (\%), and macro-averaged F1-score (\%). For qualitative analysis of learned representations, Uniform Manifold Approximation and Projection (UMAP) was configured with the Euclidean distance metric, a neighborhood size (\texttt{n\_neighbors}) of 100, and a minimum distance (\texttt{min\_dist}) of 0.1. The modality-specific preprocessing pipelines, data augmentation strategies, and training configurations are summarized in Table~\ref{tab:configurations}.

\begin{table}[H]
\centering
\caption{Implementation details of the acoustic, visual, and multimodal experiments.}
\label{tab:configurations}
\footnotesize
\renewcommand{\arraystretch}{1.35}
\setlength{\tabcolsep}{4pt}

\resizebox{0.95\textwidth}{!}{
\begin{tabular}{
|>{\raggedright\arraybackslash}p{3.3cm}
|>{\raggedright\arraybackslash}p{8.0cm}
|>{\raggedright\arraybackslash}p{5.0cm}|
}
\hline

\textbf{Experiment} &
\textbf{Preprocessing \& augmentation} &
\textbf{Training configurations} \\
\hline

\textbf{Acoustic} &
\textit{Preprocessing:} \newline
Sampling rate: 256 kHz (2-s clips) \newline
TKEO pre-emphasis ($\alpha_{\max} = 0.99$, $\alpha_{\min} = 0.1$, $\beta = 0.8$) \newline
STFT (Hann window = 4096, hop = 2048) \newline
\textit{Augmentation:} \newline
Frequency cutout (width = 24 bins, $p=0.5$) \newline
Gaussian noise ($\sigma = 0.02$)
&
Epochs: 400 \newline
Batch size: 32 \newline
Optimizer: AdamW (weight decay = 0.05) \newline
Learning rate: $1 \times 10^{-3}$ (OneCycle) \newline
Loss: Cross-entropy
\\
\hline

\textbf{Visual} &
\textit{Preprocessing:} \newline
Two-frame sampling (first and last frames) \newline
Resize to $224 \times 224$ \newline
RGB, gradient-based motion components, and vorticity (6 channels) \newline
\textit{Augmentation:} \newline
Color jitter (brightness, contrast $\in [0.85, 1.15]$) \newline
Random horizontal flip ($p=0.5$) \newline
Random rotation ($\pm15^\circ$) \newline
Random erasing ($p=0.3$, area = 5--15\%)
&
Epochs: 200 \newline
Batch size: 32 \newline
Optimizer: AdamW (weight decay = 0.05) \newline
Learning rate: $1 \times 10^{-4}$ (OneCycle) \newline
Loss: Cross-entropy \newline
Patience: 40
\\
\hline

\textbf{Multimodal} &
\textit{Visual preprocessing:} \newline
Two-frame sampling (first and last frames) \newline
Resize to $224 \times 224$ \newline
RGB, gradient-based motion components, and vorticity (6 channels) \newline
\textit{Visual augmentation:} \newline
Color jitter (brightness, contrast $\in [0.85, 1.15]$) \newline
Random horizontal flip ($p=0.5$) \newline
Random rotation ($\pm15^\circ$) \newline
Random erasing ($p=0.3$, area = 5--15\%) \newline
\textit{Acoustic preprocessing:} \newline
Sampling rate: 256 kHz (2-s clips) \newline
TKEO pre-emphasis ($\alpha_{\max} = 0.99$, $\alpha_{\min} = 0.1$, $\beta = 0.8$) \newline
STFT (Hann window = 4096, hop = 2048) \newline
\textit{Acoustic augmentation:} \newline
Frequency cutout (width = 24 bins, $p=0.5$) \newline
Gaussian noise ($\sigma = 0.02$)
&
Epochs: 350 \newline
Batch size: 32 \newline
Optimizer: AdamW (weight decay = 0.05) \newline
Learning rate: $1 \times 10^{-3}$ (OneCycle) \newline
Loss: Hierarchical boundary loss~\ref{eq:total_loss}
\\
\hline

\end{tabular}
}

\end{table}

\section{Results and discussion}\label{sec:results_discussion}

This section evaluates the acoustic and visual branches, followed by the proposed multimodal framework and ablation studies. Model behavior, deployment performance, and comparisons with existing methods are also examined.

\subsection{Results on the audio modality}

\subsubsection{Effect of TKEO-guided adaptive pre-emphasis}

The contribution of TKEO-guided adaptive pre-emphasis is first examined by comparing two configurations using the same MLP architecture. As shown in Table~\ref{tab:tkeo_ablation}, enabling TKEO increases accuracy from 90.32\% to 91.14\%, yielding a gain of 0.82 percentage points (pp). Precision, recall, and F1-score exhibit consistent improvements. Importantly, both configurations have identical model complexity (2.174~M parameters and 0.004~GFLOPs). This improvement is therefore achieved without introducing additional computational overhead.

The gain is attributed to the adaptive nature of TKEO-guided pre-emphasis, which adjusts the coefficient $\alpha_i$ according to the ratio between TKEO energy and signal energy in each frame. This enables the preprocessing stage to emphasize high-frequency components according to local signal characteristics before temporal averaging.

\begin{table}[H]
\centering
\caption{Effect of TKEO-guided adaptive pre-emphasis on classification performance (\%) and model complexity under the holdout protocol on the validation set.}
\label{tab:tkeo_ablation}
\small
\renewcommand{\arraystretch}{1.25}
\resizebox{0.85\linewidth}{!}{
\begin{tabular}{|c|c|c|c|c|c|c|}
\hline
\textbf{TKEO}
& \textbf{Accuracy}
& \textbf{Precision}
& \textbf{Recall}
& \textbf{F1-score}
& \textbf{Params (M)}
& \textbf{GFLOPs} \\
\hline
-- & 90.32 & 90.36 & 90.32 & 90.33 & 2.174 & 0.004 \\
\hline
$\checkmark$ & 91.14 & 91.13 & 91.14 & 91.11 & 2.174 & 0.004 \\
\hline
\end{tabular}
}
\end{table}

\subsubsection{MLP architecture ablation}

Following the TKEO comparison, the effect of MLP architecture is investigated using the TKEO-guided STFT representation. As reported in Table~\ref{tab:audio_mlp_depth}, the single-layer projection achieves an accuracy of 82.21\%. Introducing one hidden layer increases accuracy to approximately 90\%, highlighting the importance of nonlinear transformations for extracting discriminative information from the spectral representation.

\begin{table}[H]
\centering
\caption{Classification performance (\%) and model complexity of different MLP architectures with TKEO-guided adaptive pre-emphasis under the holdout  protocol on the validation set.}
\label{tab:audio_mlp_depth}
\small
\renewcommand{\arraystretch}{1.25}
\resizebox{\linewidth}{!}{
\begin{tabular}{|l|c|c|c|c|c|c|}
\hline
\textbf{MLP architecture}
& \textbf{Accuracy}
& \textbf{Precision}
& \textbf{Recall}
& \textbf{F1-score}
& \textbf{Params (M)}
& \textbf{GFLOPs} \\
\hline
2049 $\rightarrow$ 384
& 82.21 & 82.17 & 82.21 & 82.11 & 0.794 & 0.002 \\
\hline
2049 $\rightarrow$ 768 $\rightarrow$ 384
& 90.14 & 90.10 & 90.14 & 90.06 & 1.878 & 0.004 \\
\hline
2049 $\rightarrow$ 512 $\rightarrow$ 384
& 90.11 & 90.13 & 90.11 & 90.09 & 1.254 & 0.002 \\
\hline
2049 $\rightarrow$ 1024 $\rightarrow$ 384
& 90.89 & 90.92 & 90.89 & 90.86 & 2.501 & 0.005 \\
\hline
\textbf{2049 $\rightarrow$ 768 $\rightarrow$ 512 $\rightarrow$ 384 (proposed)}
& \textbf{91.14} & \textbf{91.13} & \textbf{91.14} & \textbf{91.11} & \textbf{2.174} & \textbf{0.004} \\
\hline
2049 $\rightarrow$ 1024 $\rightarrow$ 512 $\rightarrow$ 384
& 91.21 & 91.21 & 91.21 & 91.18 & 2.830 & 0.006 \\
\hline
2049 $\rightarrow$ 1024 $\rightarrow$ 768 $\rightarrow$ 384
& 91.11 & 91.13 & 91.11 & 91.09 & 3.192 & 0.006 \\
\hline
2049 $\rightarrow$ 1024 $\rightarrow$ 768 $\rightarrow$ 512 $\rightarrow$ 384
& 91.57 & 91.58 & 91.57 & 91.56 & 3.488 & 0.007 \\
\hline
\end{tabular}
}
\end{table}

Further increasing network capacity yields progressively smaller gains. The selected architecture (2049 $\rightarrow$ 768 $\rightarrow$ 512 $\rightarrow$ 384) achieves 91.14\% accuracy. Although the deepest configuration reaches 91.57\%, it requires 60.4\% more parameters for only a 0.43~pp improvement. This diminishing return supports the selection of the proposed architecture, which offers competitive classification performance with lower model complexity.

\subsubsection{Comparison with existing audio-only methods}

\begin{figure}[H]
    \centering
    \includegraphics[width=\textwidth]{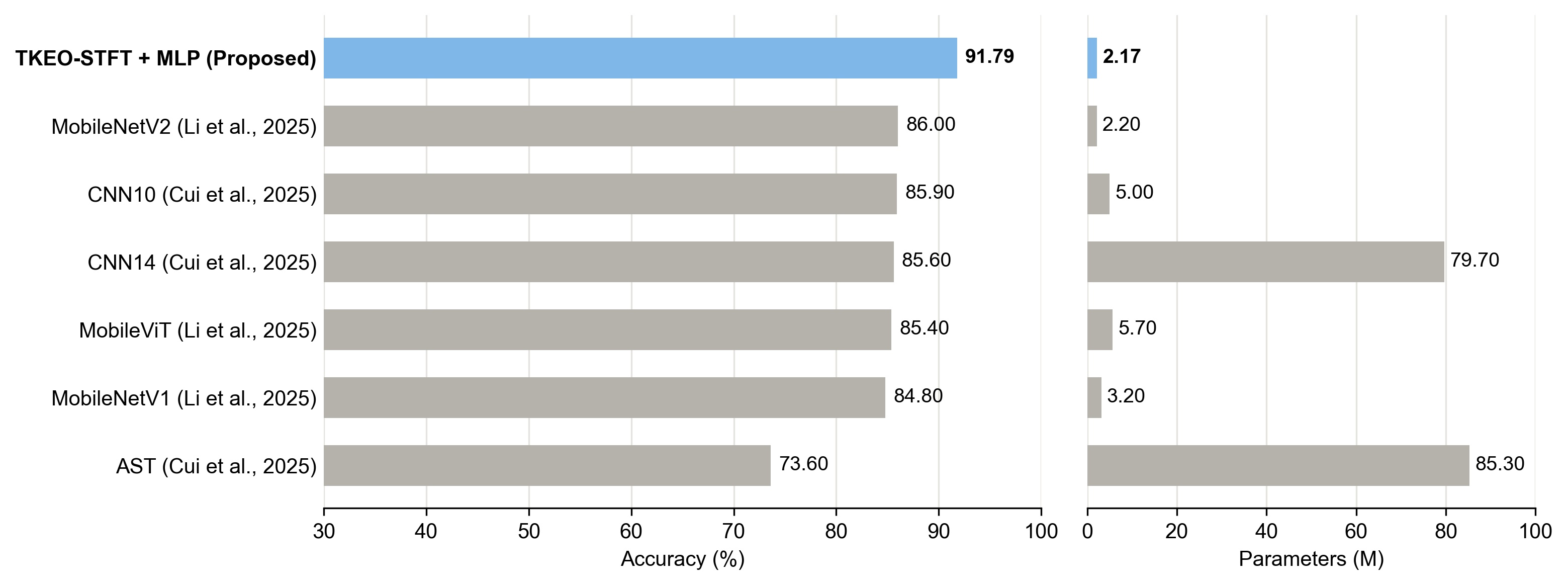}
    \caption{Classification performance of the proposed TKEO-STFT + MLP approach compared with existing audio-only methods under the holdout protocol on the AV-FFIA test set.}
    \label{fig:comparison_previous_methods}
\end{figure}

Figure~\ref{fig:comparison_previous_methods} compares the proposed approach with existing audio-only methods on the AV-FFIA test set under the holdout protocol. The proposed TKEO-STFT + MLP achieves 91.79\% accuracy, outperforming the best existing method, MobileNetV2~\citep{Li2025} (86.00\%), by 5.79~pp, while using a comparable number of parameters (2.17~M versus 2.20~M). Notably, larger models do not necessarily achieve better performance: CNN14 (79.70~M parameters) and AST (85.30~M parameters)~\citep{Cui2025} obtain only 85.60\% and 73.60\% accuracy, respectively.

A key distinction lies in the acoustic representations. The methods reported by Cui et al.~\cite{Cui2025} downsample the original 256~kHz recordings to 64~kHz and extract 128-bin Mel-spectrograms, limiting the represented frequency range to 32~kHz. In contrast, the proposed approach retains the native 256~kHz sampling rate and uses 2049 linearly spaced frequency bins, preserving spectral information up to 128~kHz. This representation retains high-frequency components discarded by downsampling and provides finer spectral detail than the Mel representation. The results suggest that preserving high-frequency information is beneficial for fish feeding sound classification, while increasing network complexity alone does not compensate for limitations in acoustic representation.

These results demonstrate the effectiveness of high-resolution spectral representations combined with a moderately sized MLP, while TKEO-guided adaptive pre-emphasis provides further improvement without increasing model complexity. Based on these findings, the TKEO-STFT + MLP configuration is adopted as the acoustic branch of AVHB-Net, providing a compact and discriminative representation for multimodal fusion.

\subsection{Results on the visual modality}

The visual branch is evaluated in terms of backbone efficiency, motion-aware input representation, and frame embedding aggregation. The experiments examine the effects of backbone selection, the integration of gradient-based motion components and vorticity, and alternative strategies for combining the first and last frame embeddings.

As shown in Table~\ref{tab:video_ablation}, replacing ConvNeXt-Tiny with the compact variant reduces the parameter count and computational cost by approximately 10.6-fold and 10.7-fold, respectively, with a 0.21~pp decrease in accuracy (94.50\% to 94.29\%). This result suggests that the compact backbone can retain comparable classification performance with substantially lower model complexity.

\begin{table}[H]
\centering
\caption{Ablation study of different compact ConvNeXt configurations with varying backbone architectures, input channels, and frame representations on the validation set using the holdout protocol.}
\label{tab:video_ablation}
\small
\renewcommand{\arraystretch}{1.15}
\resizebox{\linewidth}{!}{
\begin{tabular}{l ccc c cccc cc}
\toprule
\multirow{2}{*}{\textbf{Backbone}}
& \multicolumn{3}{c}{\textbf{Input channels}}
& \multirow{2}{*}{\textbf{Frame representation}}
& \multirow{2}{*}{\textbf{Acc. (\%)}} & \multirow{2}{*}{\textbf{Prec. (\%)}} & \multirow{2}{*}{\textbf{Rec. (\%)}} & \multirow{2}{*}{\textbf{F1 (\%)}}
& \multirow{2}{*}{\textbf{Params (M)}} & \multirow{2}{*}{\textbf{GFLOPs}} \\
\cmidrule(lr){2-4}
& RGB & $(u, v)$ & $\omega$ & & & & & & & \\
\midrule
ConvNeXt-Tiny    & \checkmark & & & $v_1 + v_2$ & 94.50 & 94.50 & 94.50 & 94.50 & 27.823 & 17.819 \\
Compact ConvNeXt & \checkmark & & & $v_1 + v_2$ & 94.29 & 94.32 & 94.29 & 94.30 & 2.613 & 1.660 \\
\midrule
Compact ConvNeXt & \checkmark & & \checkmark & $v_1 + v_2$ & 94.50 & 94.47 & 94.50 & 94.47 & 2.613 & 1.677 \\
Compact ConvNeXt & \checkmark & \checkmark & & $v_1 + v_2$ & 94.36 & 94.37 & 94.36 & 94.36 & 2.614 & 1.686 \\
\textbf{Compact ConvNeXt (proposed)} & \checkmark & \checkmark & \checkmark & $v_1 + v_2$ & \textbf{94.75} & \textbf{94.74} & \textbf{94.75} & \textbf{94.74} & 2.615 & 1.696 \\
\midrule
Compact ConvNeXt & \checkmark & \checkmark & \checkmark & $(v_1 + v_2) + |v_2 - v_1|$ & 94.50 & 94.51 & 94.50 & 94.49 & 2.616 & 1.696 \\
Compact ConvNeXt & \checkmark & \checkmark & \checkmark & $|v_2 - v_1|$ & 85.93 & 86.08 & 85.93 & 85.96 & 2.615 & 1.696 \\
\bottomrule
\end{tabular}
}
\begin{minipage}{\linewidth}
\footnotesize
\textit{Note:} $(u, v)$ denotes the gradient-based motion components, and $\omega$ denotes vorticity. $v_1$ and $v_2$ represent the embeddings of the first and last frames, respectively.
\end{minipage}
\end{table}

Regarding the input representation, adding vorticity or gradient-based motion components individually yields accuracy improvements of 0.21 and 0.07~pp, respectively, over RGB-only input. Combining both descriptors achieves the highest accuracy of 94.75\%, corresponding to a 0.46~pp increase. This result suggests that gradient-based motion components and vorticity may provide complementary information for feeding intensity recognition. These additional input channels increase the model size by only 0.002~M parameters and computational cost by 0.036~GFLOPs compared with the RGB-only compact backbone. The combined configuration also achieves a 0.25~pp higher accuracy than RGB-only ConvNeXt-Tiny, while using approximately 10.6 times fewer parameters.

The frame aggregation strategy also affects classification performance. Using only the absolute difference $|v_2-v_1|$ results in an accuracy of 85.93\%, which is 8.82~pp lower than that obtained with summation ($v_1+v_2$). This result indicates that preserving shared information between the two frame embeddings is important for classification. Combining summation with absolute difference, $(v_1+v_2)+|v_2-v_1|$, yields an accuracy of 94.50\%, which is 0.25~pp lower than summation alone. This suggests that explicitly incorporating the embedding difference does not provide an additional performance benefit in the evaluated configuration, where motion information is already included in the input representation.

The results suggest that a compact visual backbone combined with gradient-based motion components, vorticity, and summation-based frame aggregation provides a suitable configuration for the visual branch. Accordingly, the Compact ConvNeXt with six-channel inputs (RGB, gradient-based motion components, and vorticity) and summation-based embedding aggregation is adopted in the proposed multimodal framework.

\subsection{Results on the multimodal framework}

The selected acoustic and visual branches are integrated into the proposed AVHB-Net. This section presents the classification results of the multimodal framework under the original holdout protocol, followed by an incremental ablation study to investigate the contributions of its key design components.

\subsubsection{Performance of the proposed framework}
\label{sec:performance_proposed}

Table~\ref{tab:avhbn_holdout} reports the classification performance and computational complexity of the unimodal branches and AVHB-Net under the original holdout protocol on the test set. AVHB-Net achieves 97.46\% accuracy, precision, recall, and F1-score, demonstrating strong overall classification performance.

Compared with the acoustic-only branch, AVHB-Net improves accuracy from 91.79\% to 97.46\%, corresponding to a gain of 5.67 percentage points (pp). The error rate consequently decreases from 8.21\% to 2.54\%, representing a relative reduction of 69.1\%. Compared with the visual-only branch, AVHB-Net further increases accuracy from 94.71\% to 97.46\% (+2.75~pp), reducing the error rate from 5.29\% to 2.54\%, or by 52.0\% relatively. These improvements over both unimodal branches demonstrate the complementary contribution of acoustic and visual information, showing that their integration provides more discriminative representations than either modality alone.

Regarding computational complexity, AVHB-Net requires 5.386~M parameters and 1.701~GFLOPs. Compared with the visual branch, multimodal integration increases the parameter count by approximately 106.0\%, from 2.615~M to 5.386~M, while increasing computational operations by only 0.30\%, from 1.696 to 1.701~GFLOPs. This difference indicates that the additional acoustic and classification components contribute relatively little to the overall computational workload, which remains dominated by the visual branch. Thus, AVHB-Net achieves improved classification performance with only a marginal increase in computational operations over the visual-only model, although at the cost of a larger parameter footprint.

\begin{table}[H]
\caption{Classification performance and computational complexity of the unimodal branches and the proposed AVHB-Net framework under the holdout protocol on the test set (\%).}
\label{tab:avhbn_holdout}
\footnotesize
\centering
\renewcommand{\arraystretch}{1.3}
\resizebox{\linewidth}{!}{
\begin{tabular}{|l|l|c|c|c|c|c|c|}
\hline
\textbf{Modality} & \textbf{Model} & \textbf{Accuracy} & \textbf{Precision} & \textbf{Recall} & \textbf{F1-score} & \textbf{Params (M)} & \textbf{GFLOPs} \\
\hline
Acoustic & TKEO-STFT + MLP & 91.79 & 91.78 & 91.79 & 91.75 & 2.174 & 0.004 \\
\hline
Visual & Motion-aware Compact ConvNeXt & 94.71 & 94.71 & 94.71 & 94.70 & 2.615 & 1.696 \\
\hline
\textbf{Acoustic--Visual} & \textbf{AVHB-Net (proposed)} & \textbf{97.46} & \textbf{97.46} & \textbf{97.46} & \textbf{97.46} & \textbf{5.386} & \textbf{1.701} \\
\hline
\end{tabular}
}
\end{table}

\subsubsection{Ablation study of the proposed framework}

An ablation study is conducted on the validation set to examine three design components of AVHB-Net: multimodal feature fusion, training objectives, and hierarchical boundary classification. The selected configuration at each stage is carried forward to the subsequent stage.

\vspace{0.2cm}
\noindent \textit{a) Stage 1: Ablation of multimodal feature fusion strategies}
\vspace{0.2cm}

Table~\ref{tab:ablation_fusion} compares three strategies for combining the acoustic and visual embeddings under the standard cross-entropy objective. Element-wise summation achieves the highest accuracy (97.14\%), followed closely by concatenation (97.00\%), whereas gated summation yields 95.79\%. The 0.14~pp difference between summation and concatenation indicates comparable performance in the evaluated setting. All three configurations also have nearly identical parameter counts and GFLOPs, suggesting that their performance differences are primarily associated with the fusion strategy.

Summation directly combines the corresponding dimensions of the two 384-dimensional embeddings, producing a 384-dimensional fused representation. In contrast, concatenation preserves both embeddings separately and doubles the fused dimensionality to 768. Gated summation produces a lower accuracy, with a 1.35~pp difference relative to summation. Based on the highest observed accuracy and the more compact fused representation, element-wise summation is selected for the subsequent stages.

\begin{table}[H]
\centering
\caption{Ablation study of different multimodal feature fusion strategies for combining the audio and visual embeddings under the holdout protocol on the validation set.}
\label{tab:ablation_fusion}
\small
\renewcommand{\arraystretch}{1.15}
\resizebox{\linewidth}{!}{
\begin{tabular}{l c c cccc cc}
\toprule
\textbf{Fusion strategy}
& \textbf{Formulation}
& \textbf{Fused dim.}
& \textbf{Acc. (\%)} & \textbf{Prec. (\%)} & \textbf{Rec. (\%)} & \textbf{F1 (\%)}
& \textbf{Params (M)} & \textbf{GFLOPs} \\
\midrule
Concatenation & $[\mathbf{f}_A ; \mathbf{f}_V]$ & 768 & 97.00 & 96.99 & 97.00 & 96.99 & 4.791 & 1.700 \\
Gated sum & $\alpha_A \mathbf{f}_A + \alpha_V \mathbf{f}_V$ & 384 & 95.79 & 95.79 & 95.79 & 95.78 & 4.790 & 1.700 \\
\textbf{Sum (proposed)} & $\mathbf{f}_A + \mathbf{f}_V$ & 384 & \textbf{97.14} & \textbf{97.13} & \textbf{97.14} & \textbf{97.14} & 4.788 & 1.700 \\
\bottomrule
\end{tabular}
}

\vspace{0.8mm}
\begin{minipage}{\textwidth}
\scriptsize
\textit{Note:} $\mathbf{f}_A, \mathbf{f}_V \in \mathbb{R}^{384}$ denote the audio and visual embeddings, respectively. In the gated sum, $(\alpha_A, \alpha_V) = \mathrm{softmax}\big(\mathbf{W}[\mathbf{f}_A ; \mathbf{f}_V]\big)$ with $\mathbf{W} \in \mathbb{R}^{2 \times 768}$.
\end{minipage}
\end{table}

\vspace{0.2cm}
\noindent \textit{b) Stage 2: Ablation of training objective configurations}
\vspace{0.2cm}

Table~\ref{tab:ablation_loss} examines the effects of different training objective configurations, with all video tie-breakers disabled. Using only the multimodal classification loss $\mathcal{L}_{\mathrm{cls}}$ achieves an accuracy of 97.11\%. Adding the auxiliary unimodal loss with $\lambda_{\mathrm{aux}} = 0.3$ increases accuracy to 97.39\%, a gain of 0.28 percentage points (pp). Increasing the auxiliary loss weight to 0.4, 0.5, or 0.7 does not yield further improvements, indicating that a relatively low weight provides the most favorable result among the evaluated configurations.

The hierarchical boundary loss produces a larger improvement when used independently, reaching 97.46\% accuracy at $\lambda_{\mathrm{hb}} = 0.5$, corresponding to a gain of 0.35~pp over the classification-only baseline. A lower weight of 0.3 provides a smaller improvement, while increasing it to 0.7 reduces accuracy to 97.39\%. Combining the auxiliary and hierarchical boundary losses with $\lambda_{\mathrm{aux}} = 0.3$ and $\lambda_{\mathrm{hb}} = 0.5$ achieves the highest observed accuracy of 97.50\%. Although this is a modest improvement of 0.04~pp over using the hierarchical boundary loss alone, the combined objective yields the best validation result. This configuration is therefore adopted for the subsequent stage.

\begin{table}[H]
\centering
\caption{Ablation of training objective configurations with video tie-breakers disabled under the holdout protocol on the validation set.}
\label{tab:ablation_loss}
\small
\renewcommand{\arraystretch}{1.15}
\resizebox{\linewidth}{!}{
\begin{tabular}{ccc cc cccc}
\toprule
\multicolumn{3}{c}{\textbf{Loss components}}
& \multicolumn{2}{c}{\textbf{Loss weights}}
& \multirow{2}{*}{\textbf{Accuracy (\%)}} & \multirow{2}{*}{\textbf{Precision (\%)}} & \multirow{2}{*}{\textbf{Recall (\%)}} & \multirow{2}{*}{\textbf{F1-score (\%)}} \\
\cmidrule(lr){1-3} \cmidrule(lr){4-5}
$\mathcal{L}_{\mathrm{cls}}$ & $\mathcal{L}_{\mathrm{aux}}$ & $\mathcal{L}_{\mathrm{hb}}$ & $\lambda_{\mathrm{aux}}$ & $\lambda_{\mathrm{hb}}$ & & & & \\
\midrule
\checkmark & & & -- & -- & 97.11 & 97.10 & 97.11 & 97.10 \\
\midrule
\checkmark & \checkmark & & 0.3 & -- & 97.39 & 97.39 & 97.39 & 97.39 \\
\checkmark & \checkmark & & 0.4 & -- & 97.29 & 97.28 & 97.29 & 97.28 \\
\checkmark & \checkmark & & 0.5 & -- & 97.32 & 97.32 & 97.32 & 97.32 \\
\checkmark & \checkmark & & 0.7 & -- & 97.25 & 97.25 & 97.25 & 97.24 \\
\checkmark & & \checkmark & -- & 0.3 & 97.18 & 97.17 & 97.18 & 97.17 \\
\checkmark & & \checkmark & -- & 0.5 & 97.46 & 97.46 & 97.46 & 97.46 \\
\checkmark & & \checkmark & -- & 0.7 & 97.39 & 97.39 & 97.39 & 97.39 \\
\midrule
\checkmark & \checkmark & \checkmark & \textbf{0.3} & \textbf{0.5} & \textbf{97.50} & \textbf{97.50} & \textbf{97.50} & \textbf{97.49} \\
\bottomrule
\end{tabular}
}

\vspace{0.8mm}
\begin{minipage}{\textwidth}
\scriptsize
\textit{Note:} $\mathcal{L}_{\mathrm{cls}}$ denotes the cross-entropy loss of the multimodal prediction, $\mathcal{L}_{\mathrm{aux}}$ denotes the auxiliary losses of the audio and visual modalities, and $\mathcal{L}_{\mathrm{hb}}$ denotes the hierarchical boundary loss. $\lambda_{\mathrm{aux}}$ and $\lambda_{\mathrm{hb}}$ are the corresponding loss weights.
\end{minipage}
\end{table}

\vspace{0.2cm}
\noindent \textit{c) Stage 3: Ablation of classification head configurations}
\vspace{0.2cm}

Table~\ref{tab:ablation_head} evaluates the effects of video tie-breakers and boundary head architecture, starting from the best training objective configuration selected in Stage~2. The placement of the tie-breakers is guided by the unimodal confusion matrices in Table~\ref{tab:confusion_matrices_under_holdout}. Misclassifications are concentrated between adjacent intensity classes, particularly around the Medium class, whereas confusion between Weak and Strong is almost absent. Accordingly, tie-breakers are introduced at the Weak--Medium (B12) and Medium--Strong (B23) boundaries. The visual modality is selected to provide additional evidence at these boundaries because its motion-aware representation exhibits fewer misclassifications between the corresponding adjacent classes than the acoustic modality. The contribution of each tie-breaker is scaled by $e^{-|z^{F}_{ij}|}$, allowing visual evidence to exert greater influence when the corresponding fused boundary decision is uncertain.

Enabling B12 or B23 individually increases accuracy from 97.50\% to 97.64\% and 97.61\%, respectively. Activating both tie-breakers yields 97.82\%, an improvement of 0.32~pp over the configuration without tie-breakers. The additional tie-breakers introduce only approximately 0.001~M parameters, with no measurable increase in GFLOPs. These results indicate that incorporating visual evidence at both adjacent-class boundaries provides a higher validation accuracy than using either tie-breaker individually.

With both tie-breakers enabled, the boundary head architecture is further examined. The configurations with 128 and 192 hidden units achieve accuracies of 97.68\% and 97.75\%, respectively, both below the 97.82\% obtained with linear heads. Increasing the hidden dimension to 256 yields the highest observed accuracy of 97.93\%, with corresponding precision, recall, and F1-score of 97.92\%, 97.93\%, and 97.93\%. This represents a further improvement of 0.11~pp over the linear heads, at the cost of an additional 0.594~M parameters (from 4.792~M to 5.386~M), while GFLOPs increase by only 0.001 (from 1.700 to 1.701). Based on the highest observed validation accuracy, the 256-unit boundary heads are selected for the final AVHB-Net configuration.

\begin{table}[H]
\centering
\caption{Confusion matrices of (a) the proposed acoustic-only model, (b) the proposed visual-only model, and (c) the multimodal AVHB-Net framework under the holdout protocol on the validation set.}
\label{tab:confusion_matrices_under_holdout}

\footnotesize
\renewcommand{\arraystretch}{1.25}
\setlength{\tabcolsep}{6pt}
\captionsetup[subtable]{font=footnotesize,skip=3pt}

% --------------------------------------------------------------------
% 1. Audio Baseline
% --------------------------------------------------------------------
\begin{subtable}[t]{0.6\linewidth}
\centering
\caption{Audio modality}

\resizebox{\linewidth}{!}{%
\begin{tabular}{|l|c|c|c|c|}
\hline
\multirow{2}{*}{\textbf{True label}}
& \multicolumn{4}{c|}{\textbf{Predicted label}} \\
\cline{2-5}
& \textbf{None}
& \textbf{Weak}
& \textbf{Medium}
& \textbf{Strong} \\
\hline
\textbf{None}
& \textbf{675}
& 12
& 4
& 9 \\
\hline
\textbf{Weak}
& 1
& \textbf{670}
& 28
& 1 \\
\hline
\textbf{Medium}
& 2
& 44
& \textbf{578}
& 76 \\
\hline
\textbf{Strong}
& 10
& 1
& 60
& \textbf{629} \\
\hline
\end{tabular}%
}
\end{subtable}

\vspace{0.9em}

% --------------------------------------------------------------------
% 2. Video Baseline
% --------------------------------------------------------------------
\begin{subtable}[t]{0.6\linewidth}
\centering
\caption{Visual modality}

\resizebox{\linewidth}{!}{%
\begin{tabular}{|l|c|c|c|c|}
\hline
\multirow{2}{*}{\textbf{True label}}
& \multicolumn{4}{c|}{\textbf{Predicted label}} \\
\cline{2-5}
& \textbf{None}
& \textbf{Weak}
& \textbf{Medium}
& \textbf{Strong} \\
\hline
\textbf{None}
& \textbf{679}
& 4
& 6
& 11 \\
\hline
\textbf{Weak}
& 2
& \textbf{682}
& 14
& 2 \\
\hline
\textbf{Medium}
& 3
& 27
& \textbf{645}
& 25 \\
\hline
\textbf{Strong}
& 21
& 1
& 31
& \textbf{647} \\
\hline
\end{tabular}%
}
\end{subtable}

\vspace{0.9em}

% --------------------------------------------------------------------
% 3. Proposed Multimodal Framework
% --------------------------------------------------------------------
\begin{subtable}[t]{0.6\linewidth}
\centering
\caption{Multimodal framework}

\resizebox{\linewidth}{!}{%
\begin{tabular}{|l|c|c|c|c|}
\hline
\multirow{2}{*}{\textbf{True label}}
& \multicolumn{4}{c|}{\textbf{Predicted label}} \\
\cline{2-5}
& \textbf{None}
& \textbf{Weak}
& \textbf{Medium}
& \textbf{Strong} \\
\hline
\textbf{None}
& \textbf{696}
& 0
& 1
& 3 \\
\hline
\textbf{Weak}
& 0
& \textbf{692}
& 8
& 0 \\
\hline
\textbf{Medium}
& 2
& 12
& \textbf{673}
& 13 \\
\hline
\textbf{Strong}
& 7
& 0
& 12
& \textbf{681} \\
\hline
\end{tabular}%
}
\end{subtable}

\end{table}

\begin{table}[H]
\centering
\caption{Ablation of video tie-breakers and boundary head configurations under the holdout protocol on the validation set.}
\label{tab:ablation_head}
\small
\renewcommand{\arraystretch}{1.15}
\resizebox{\linewidth}{!}{
\begin{tabular}{>{\centering\arraybackslash}p{1.6cm} >{\centering\arraybackslash}p{1.6cm} c cccc cc}
\toprule
\multicolumn{2}{c}{\textbf{Video tie-breakers}}
& \multirow{2}{*}{\textbf{Boundary head}}
& \multirow{2}{*}{\textbf{Acc. (\%)}} & \multirow{2}{*}{\textbf{Prec. (\%)}} & \multirow{2}{*}{\textbf{Rec. (\%)}} & \multirow{2}{*}{\textbf{F1 (\%)}}
& \multirow{2}{*}{\textbf{Params (M)}} & \multirow{2}{*}{\textbf{GFLOPs}} \\
\cmidrule(lr){1-2}
B12 & B23 & & & & & & & \\
\midrule
 & & 384 $\rightarrow$ 1 & 97.50 & 97.50 & 97.50 & 97.49 & 4.791 & 1.700 \\
\midrule
\checkmark & & 384 $\rightarrow$ 1 & 97.64 & 97.64 & 97.64 & 97.64 & 4.792 & 1.700 \\
 & \checkmark & 384 $\rightarrow$ 1 & 97.61 & 97.60 & 97.61 & 97.60 & 4.792 & 1.700 \\
\checkmark & \checkmark & 384 $\rightarrow$ 1 & 97.82 & 97.82 & 97.82 & 97.82 & 4.792 & 1.700 \\
\midrule
\checkmark & \checkmark & 384 $\rightarrow$ 128 $\rightarrow$ 1 & 97.68 & 97.67 & 97.68 & 97.67 & 5.088 & 1.701 \\
\checkmark & \checkmark & 384 $\rightarrow$ 192 $\rightarrow$ 1 & 97.75 & 97.75 & 97.75 & 97.75 & 5.237 & 1.701 \\
\textbf{\checkmark} & \textbf{\checkmark} & \textbf{384 $\rightarrow$ 256 $\rightarrow$ 1 (proposed)} & \textbf{97.93} & \textbf{97.92} & \textbf{97.93} & \textbf{97.93} & \textbf{5.386} & \textbf{1.701} \\
\bottomrule
\end{tabular}
}

\vspace{0.8mm}
\begin{minipage}{\textwidth}
\scriptsize
\textit{Note:} B12 and B23 denote the video tie-breakers on the Weak--Medium and Medium--Strong boundaries, respectively. The boundary head structure is shared by all binary heads. The first row corresponds to the best configuration in Table~\ref{tab:ablation_loss}.
\end{minipage}
\end{table}

\subsubsection{Performance under the cross-validation protocol}
\label{sec:performance_proposed_cv}

Table~\ref{tab:proposed_framework_results} reports the classification performance and computational complexity of the selected unimodal branches and AVHB-Net under the five-fold cross-validation protocol. Among the two unimodal models, the visual branch achieves higher performance than the acoustic branch, with an accuracy of 94.02 $\pm$ 0.37\% and an F1-score of 94.07 $\pm$ 0.39\%, compared with 90.43 $\pm$ 0.21\% and 90.66 $\pm$ 0.17\%, respectively. Integrating both modalities further improves performance, with AVHB-Net achieving 96.79 $\pm$ 0.42\% accuracy and 96.86 $\pm$ 0.39\% F1-score. Compared with the visual-only and acoustic-only models, this corresponds to gains of 2.77 and 6.36 percentage points (pp) in accuracy, and 2.79 and 6.20~pp in F1-score, respectively.

In terms of classification errors, AVHB-Net reduces the error rate to 3.21\%, compared with 5.98\% for the visual branch and 9.57\% for the acoustic branch. These reductions correspond to relative error reductions of 46.3\% and 66.5\%, respectively. Across the five folds, AVHB-Net exhibits standard deviations ranging from 0.38 to 0.42~pp across the four evaluation metrics, indicating limited variation in performance across different data partitions.

\begin{table}[H]
\caption{Classification performance (\%) and computational complexity of the unimodal branches and the proposed AVHB-Net framework evaluated on the held-out test folds under the 5-fold cross-validation protocol.}
\label{tab:proposed_framework_results}
\footnotesize
\centering
\renewcommand{\arraystretch}{1.3}
\resizebox{\linewidth}{!}{
\begin{tabular}{|l|l|c|c|c|c|c|c|}
\hline
\textbf{Modality} & \textbf{Model} & \textbf{Accuracy} & \textbf{Precision} & \textbf{Recall} & \textbf{F1-score} & \textbf{Params (M)} & \textbf{GFLOPs} \\
\hline
Acoustic & TKEO-STFT + MLP & 90.43 $\pm$ 0.21 & 90.69 $\pm$ 0.23 & 90.67 $\pm$ 0.13 & 90.66 $\pm$ 0.17 & 2.174 & 0.004 \\
\hline
Visual & Motion-aware Compact ConvNeXt & 94.02 $\pm$ 0.37 & 94.05 $\pm$ 0.39 & 94.10 $\pm$ 0.42 & 94.07 $\pm$ 0.39 & 2.615 & 1.696 \\
\hline
\textbf{Acoustic--Visual} & \textbf{AVHB-Net (proposed)} & \textbf{96.79 $\pm$ 0.42} & \textbf{96.81 $\pm$ 0.40} & \textbf{96.91 $\pm$ 0.38} & \textbf{96.86 $\pm$ 0.39} & \textbf{5.386} & \textbf{1.701} \\
\hline
\end{tabular}
}
\end{table}

Regarding computational complexity, AVHB-Net requires 5.386~M parameters and 1.701~GFLOPs. Compared with the visual-only branch, multimodal integration increases the parameter count by 2.771~M, while the computational cost increases by only 0.005~GFLOPs. This indicates that the proposed framework achieves higher classification performance with a small increase in computational cost, although its parameter count is higher.

The five-fold cross-validation results demonstrate that AVHB-Net achieves better classification performance than either unimodal branch, with relatively limited variation across the five folds.

\subsubsection{Confusion matrix analysis}
\label{sec:confusion}

To examine class-wise classification behavior under the five-fold cross-validation protocol on the held-out test folds, Table~\ref{tab:confusion_matrices} presents the confusion matrices of the acoustic-only model (TKEO-STFT + MLP), the 6-channel motion-aware visual-only model (Compact ConvNeXt), and the complete multimodal framework (AVHB-Net). The reported values represent the mean and standard deviation of the number of samples across the five folds.

As shown in Table~\ref{tab:cm_audio}, the acoustic-only branch achieves recall values of 96.88\% for None, 93.66\% for Weak, 81.05\% for Medium, and 91.10\% for Strong. Medium is the most challenging class, with 87.20 samples misclassified as Weak and 160.00 as Strong per fold, on average. Similarly, 86.80 Weak samples and 104.20 Strong samples are misclassified as Medium. The combined errors across the Weak--Medium and Medium--Strong boundaries are 174.00 and 264.20 samples, respectively. These results show that acoustic classification errors are concentrated primarily between adjacent feeding intensity levels, particularly around Medium. One possible explanation is that the time-averaged spectral representation does not fully preserve the temporal and spectral variations needed to distinguish acoustically similar feeding intensities.

The visual branch (Table~\ref{tab:cm_video}) improves recall for Weak (96.40\%), Medium (89.67\%), and Strong (93.51\%), while maintaining a comparable recall for None (96.84\%). The errors across the Weak--Medium boundary decrease to 116.40 samples, while those across the Medium--Strong boundary decrease to 126.60 samples per fold, on average. These results suggest that the motion-aware visual representation provides useful information for distinguishing adjacent feeding intensity levels. Nevertheless, confusion between None and Strong remains, with 32.00 Strong samples classified as None and 18.60 None samples classified as Strong. This indicates that the visual branch alone does not fully resolve the distinction between background conditions and intense feeding activity.

AVHB-Net (Table~\ref{tab:cm_multimodal}) further improves recall across all four classes, reaching 99.08\% for None, 97.97\% for Weak, 94.64\% for Medium, and 95.95\% for Strong. The most notable improvements occur for the Medium class, whose recall increases by 13.59 percentage points (pp) over the acoustic branch and 4.97~pp over the visual branch. At the Weak--Medium boundary, the total number of errors decreases to 64.80 samples per fold, comprising 31.80 Weak-to-Medium and 33.00 Medium-to-Weak errors. This represents reductions of 62.76\% and 44.33\% relative to the acoustic and visual branches, respectively. Similarly, errors across the Medium--Strong boundary decrease to 79.80 samples, comprising 37.60 Medium-to-Strong and 42.20 Strong-to-Medium errors. The corresponding reductions are 69.80\% and 36.97\%. Confusion between Weak and Strong is also limited to an average of 1.00 sample across both directions. These results show that the multimodal framework improves discrimination between adjacent feeding intensity classes, with particularly clear gains for Medium.

\begin{table}[H]
\centering
\caption{Confusion matrices of (a) the proposed acoustic-only model, (b) the proposed visual-only model, and (c) the multimodal AVHB-Net framework across the held-out test folds.}
\label{tab:confusion_matrices}

\footnotesize
\renewcommand{\arraystretch}{1.25}
\setlength{\tabcolsep}{6pt}
\captionsetup[subtable]{font=footnotesize,skip=3pt}

% --------------------------------------------------------------------
% 1. Audio Baseline
% --------------------------------------------------------------------
\begin{subtable}[t]{0.72\linewidth}
\centering
\caption{Audio modality}
\label{tab:cm_audio}

\resizebox{\linewidth}{!}{%
\begin{tabular}{|l|c|c|c|c|}
\hline
\multirow{2}{*}{\textbf{True label}}
& \multicolumn{4}{c|}{\textbf{Predicted label}} \\
\cline{2-5}
& \textbf{None}
& \textbf{Weak}
& \textbf{Medium}
& \textbf{Strong} \\
\hline
\textbf{None}
& \textbf{943.80 $\pm$ 5.81}
& 6.60 $\pm$ 3.36
& 6.40 $\pm$ 3.58
& 17.40 $\pm$ 2.41 \\
\hline
\textbf{Weak}
& 5.80 $\pm$ 3.77
& \textbf{1494.60 $\pm$ 11.93}
& 86.80 $\pm$ 13.72
& 8.60 $\pm$ 4.16 \\
\hline
\textbf{Medium}
& 4.40 $\pm$ 1.52
& 87.20 $\pm$ 12.19
& \textbf{1076.40 $\pm$ 6.77}
& 160.00 $\pm$ 8.43 \\
\hline
\textbf{Strong}
& 27.40 $\pm$ 5.94
& 3.20 $\pm$ 1.48
& 104.20 $\pm$ 17.78
& \textbf{1380.60 $\pm$ 16.98} \\
\hline
\end{tabular}%
}
\end{subtable}

\vspace{0.9em}

% --------------------------------------------------------------------
% 2. Video Baseline
% --------------------------------------------------------------------
\begin{subtable}[t]{0.72\linewidth}
\centering
\caption{Visual modality}
\label{tab:cm_video}

\resizebox{\linewidth}{!}{%
\begin{tabular}{|l|c|c|c|c|}
\hline
\multirow{2}{*}{\textbf{True label}}
& \multicolumn{4}{c|}{\textbf{Predicted label}} \\
\cline{2-5}
& \textbf{None}
& \textbf{Weak}
& \textbf{Medium}
& \textbf{Strong} \\
\hline
\textbf{None}
& \textbf{943.40 $\pm$ 11.28}
& 5.60 $\pm$ 2.07
& 6.60 $\pm$ 3.71
& 18.60 $\pm$ 6.43 \\
\hline
\textbf{Weak}
& 5.00 $\pm$ 4.24
& \textbf{1538.40 $\pm$ 6.35}
& 48.40 $\pm$ 3.44
& 4.00 $\pm$ 2.35 \\
\hline
\textbf{Medium}
& 5.40 $\pm$ 3.78
& 68.00 $\pm$ 16.39
& \textbf{1190.80 $\pm$ 10.66}
& 63.80 $\pm$ 10.87 \\
\hline
\textbf{Strong}
& 32.00 $\pm$ 7.65
& 3.60 $\pm$ 2.07
& 62.80 $\pm$ 5.93
& \textbf{1417.00 $\pm$ 12.10} \\
\hline
\end{tabular}%
}
\end{subtable}

\vspace{0.9em}

% --------------------------------------------------------------------
% 3. Proposed Multimodal Framework
% --------------------------------------------------------------------
\begin{subtable}[t]{0.72\linewidth}
\centering
\caption{Multimodal framework}
\label{tab:cm_multimodal}

\resizebox{\linewidth}{!}{%
\begin{tabular}{|l|c|c|c|c|}
\hline
\multirow{2}{*}{\textbf{True label}}
& \multicolumn{4}{c|}{\textbf{Predicted label}} \\
\cline{2-5}
& \textbf{None}
& \textbf{Weak}
& \textbf{Medium}
& \textbf{Strong} \\
\hline
\textbf{None}
& \textbf{965.20 $\pm$ 3.42}
& 0.40 $\pm$ 0.55
& 0.80 $\pm$ 1.10
& 7.80 $\pm$ 3.56 \\
\hline
\textbf{Weak}
& 0.00 $\pm$ 0.00
& \textbf{1563.40 $\pm$ 5.73}
& 31.80 $\pm$ 6.06
& 0.60 $\pm$ 0.55 \\
\hline
\textbf{Medium}
& 0.60 $\pm$ 0.89
& 33.00 $\pm$ 5.66
& \textbf{1256.80 $\pm$ 8.58}
& 37.60 $\pm$ 6.27 \\
\hline
\textbf{Strong}
& 18.80 $\pm$ 3.35
& 0.40 $\pm$ 0.89
& 42.20 $\pm$ 13.66
& \textbf{1454.00 $\pm$ 16.36} \\
\hline
\end{tabular}%
}
\end{subtable}

\end{table}

AVHB-Net also improves the distinction between background conditions and active feeding. The None class achieves a recall of 99.08\%, with only 9.00 samples per fold misclassified as feeding classes, on average. In particular, only 0.40 None samples are classified as Weak, while no Weak samples are classified as None. The number of Strong samples misclassified as None also decreases from 32.00 in the visual branch to 18.80 in AVHB-Net, a reduction of 41.25\%. The total number of misclassified samples decreases from 518.00 for the acoustic branch and 323.80 for the visual branch to 174.00 for AVHB-Net. Taken together, these findings indicate that combining acoustic and motion-aware visual information within the hierarchical classification framework improves class-wise discrimination, particularly for adjacent feeding intensity levels and the distinction between background conditions and active feeding.

\subsection{Learning curves and training stability analysis}

\begin{figure}[H]
    \centering
    \begin{subfigure}[b]{\textwidth}
        \centering
        \includegraphics[width=0.95\textwidth]{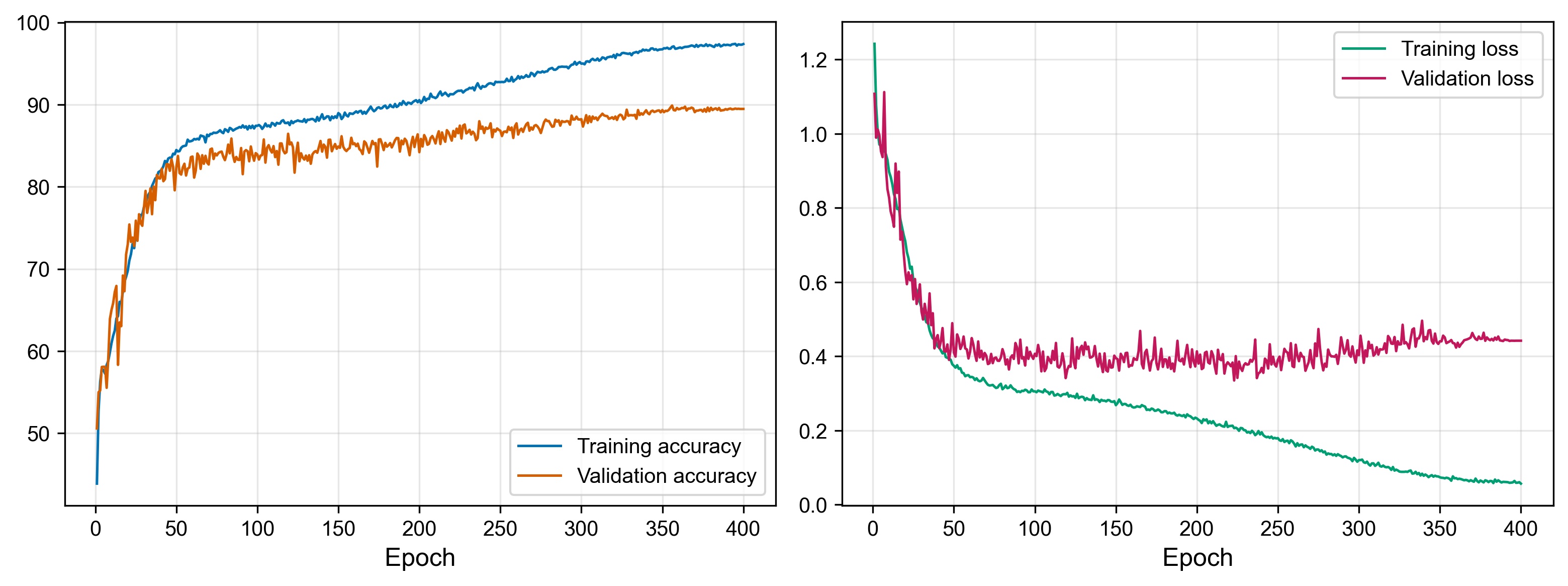}
        \caption{Audio modality}
        \label{fig:lc_audio}
    \end{subfigure}

    \vspace{0.3cm}

    \begin{subfigure}[b]{\textwidth}
        \centering
        \includegraphics[width=0.95\textwidth]{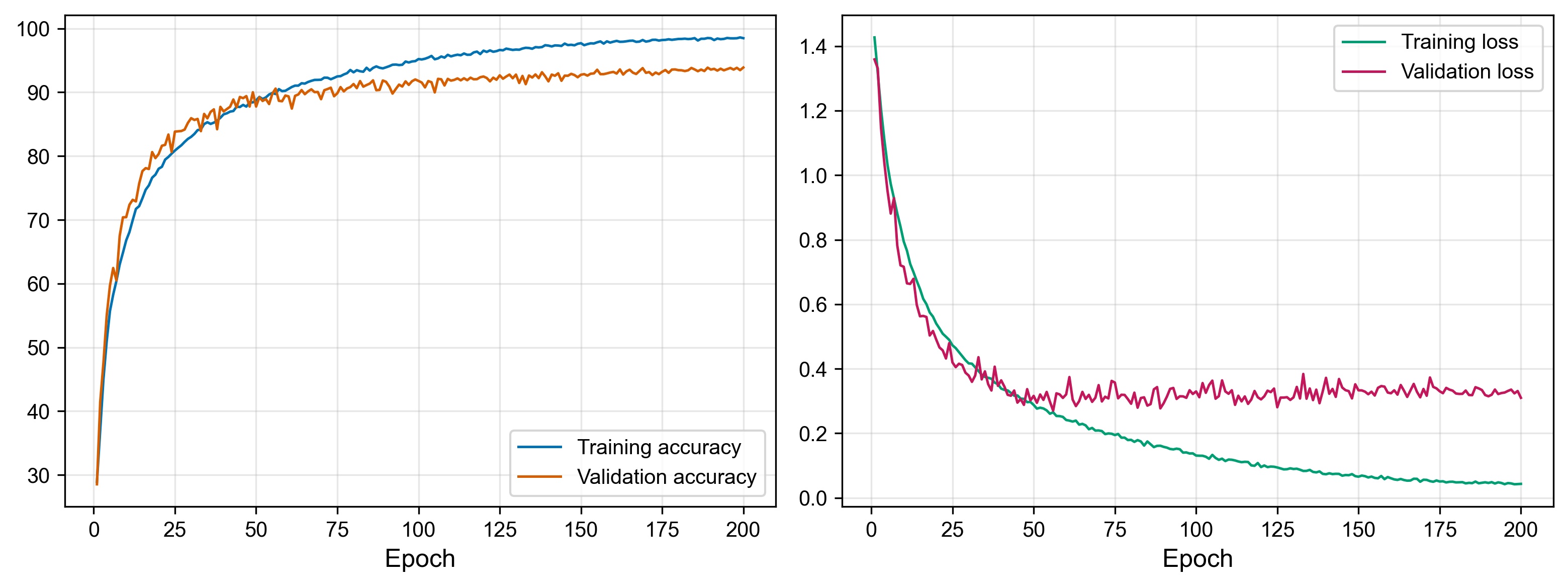}
        \caption{Visual modality}
        \label{fig:lc_visual}
    \end{subfigure}

    \vspace{0.3cm}

    \begin{subfigure}[b]{\textwidth}
        \centering
        \includegraphics[width=0.95\textwidth]{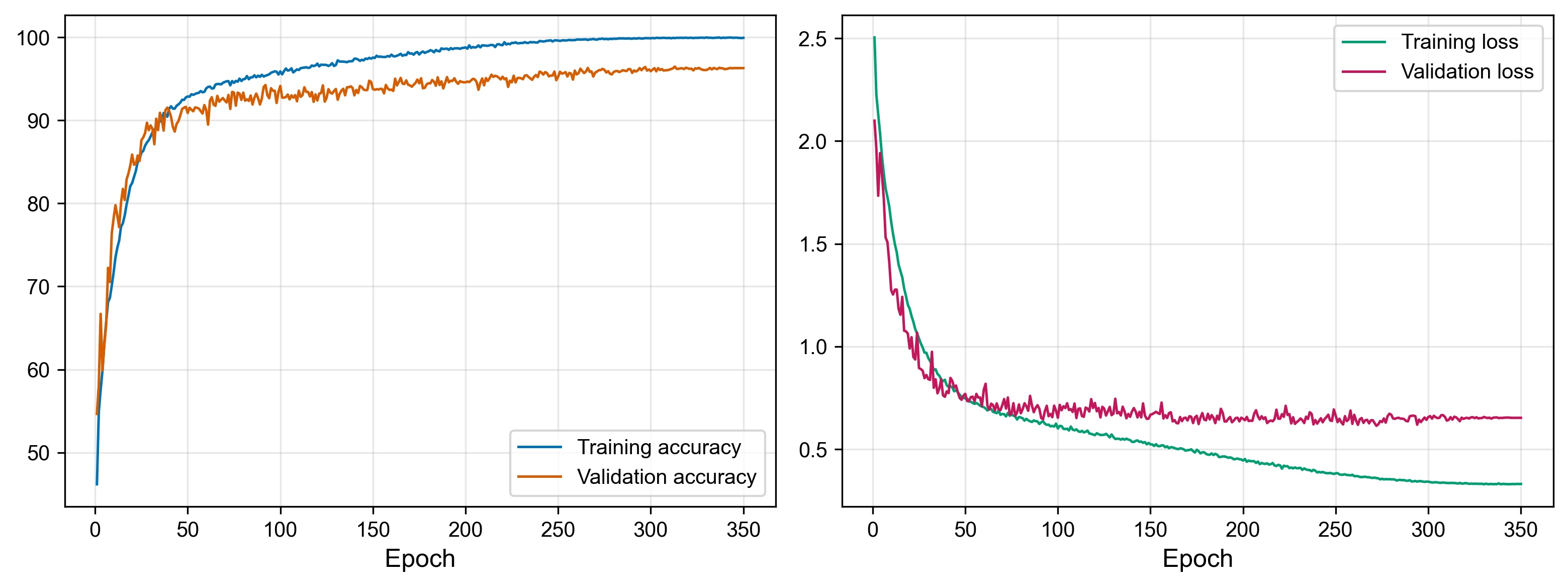}
        \caption{Multimodal framework}
        \label{fig:lc_multimodal}
    \end{subfigure}

   \caption{Training and validation accuracy (left) and loss (right) curves of (a) the acoustic branch, (b) the visual branch, and (c) the proposed multimodal framework (AVHB-Net).}
    \label{fig:learning_curves}
\end{figure}

Figure~\ref{fig:learning_curves} illustrates the training and validation trajectories of the three models on a representative fold (Fold 0), providing insights into their convergence behavior and generalization performance. All models exhibit rapid initial learning, followed by gradual performance improvements, although their validation trajectories differ in stability.

The acoustic branch (Figure~\ref{fig:lc_audio}) reaches approximately 84\% validation accuracy within the first 60 epochs, followed by slower improvement to a peak of 89.88\%. However, its validation accuracy exhibits noticeable fluctuations throughout training. After approximately 200 epochs, the training loss continues to decrease to around 0.06, whereas the validation loss fluctuates around 0.35--0.45. This widening gap indicates a growing difference between training and validation performance. The slight increase in validation loss toward the end of training, despite continued accuracy improvement, also suggests changes in prediction confidence that are not reflected by accuracy alone.

The visual branch (Figure~\ref{fig:lc_visual}) exhibits smoother convergence, with validation accuracy exceeding 90\% by approximately epoch 50 and reaching 93.88\%. Its validation loss stabilizes around 0.30--0.33 after approximately 100 epochs, while the training loss continues to decrease to around 0.04. Compared with the acoustic branch, the smaller fluctuations in validation accuracy and the stable validation loss indicate more consistent validation behavior throughout training.

AVHB-Net (Figure~\ref{fig:lc_multimodal}) achieves the highest validation accuracy, exceeding 90\% within the first 50 epochs and gradually reaching 96.49\%. Its validation accuracy also exhibits smaller fluctuations than that of the acoustic branch, while the gap between training and validation accuracy remains relatively narrow. During the final 100 epochs, the validation loss remains stable despite a continued decrease in training loss, suggesting that further optimization on the training data does not lead to an observable deterioration in validation performance. The multimodal training and validation losses are higher in absolute value than those of the unimodal models. However, direct comparison is not appropriate because AVHB-Net optimizes the composite objective in Eq.~\ref{eq:total_loss}, which includes gate, pairwise, and auxiliary loss terms in addition to the classification loss.

The learning curves show that AVHB-Net combines higher validation accuracy with relatively stable validation trajectories. The visual branch also exhibits smoother learning behavior than the acoustic branch, while multimodal integration further improves validation performance and reduces the fluctuations observed in acoustic-only training.

\subsection{Feature representation visualization}
\label{sec:umap}

\begin{figure}[H]
    \centering
    \begin{subfigure}[b]{0.48\textwidth}
        \centering
        \includegraphics[width=\textwidth]{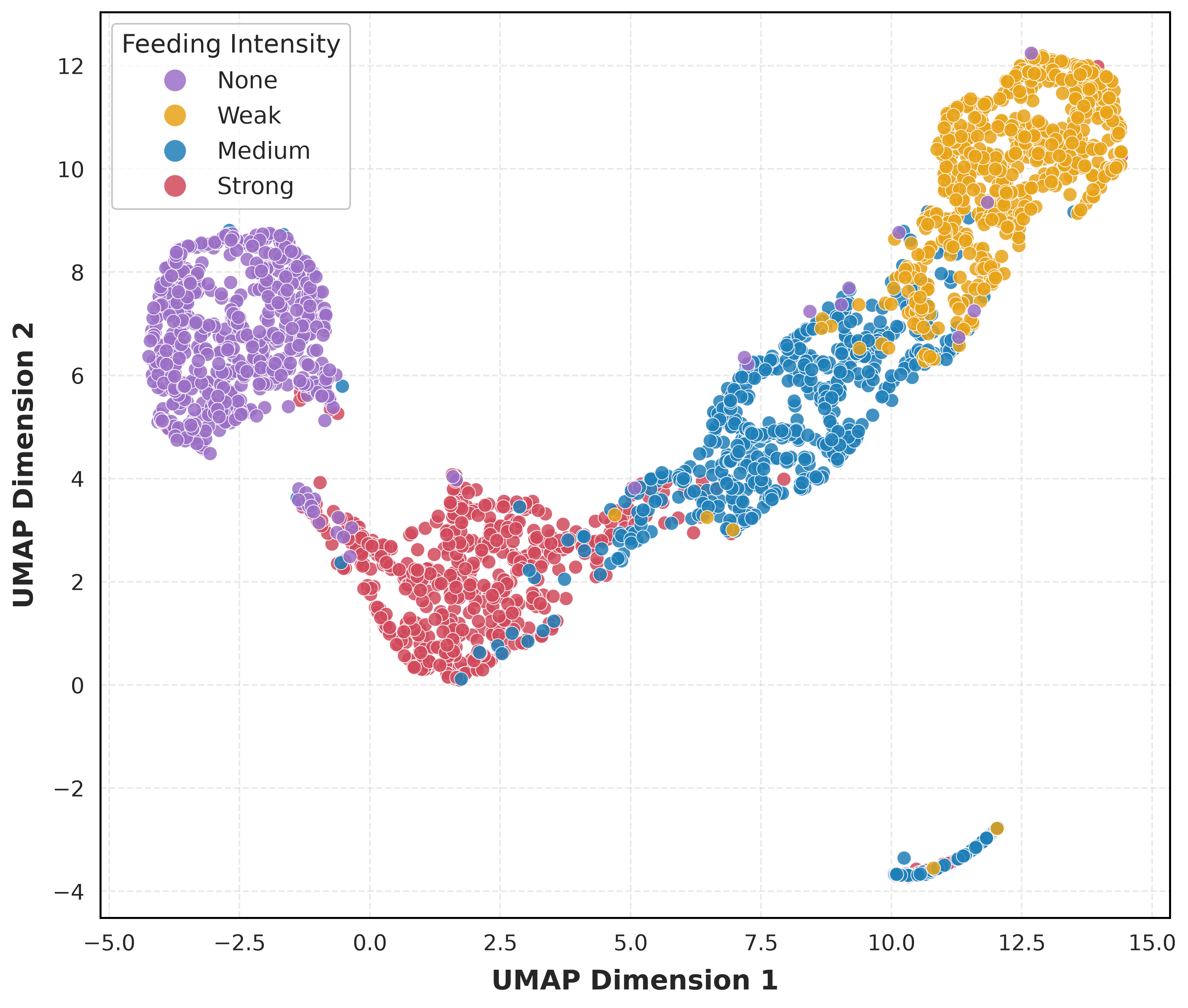}
        \caption{Audio modality}
        \label{fig:umap_audio}
    \end{subfigure}
    \hfill
    \begin{subfigure}[b]{0.48\textwidth}
        \centering
        \includegraphics[width=\textwidth]{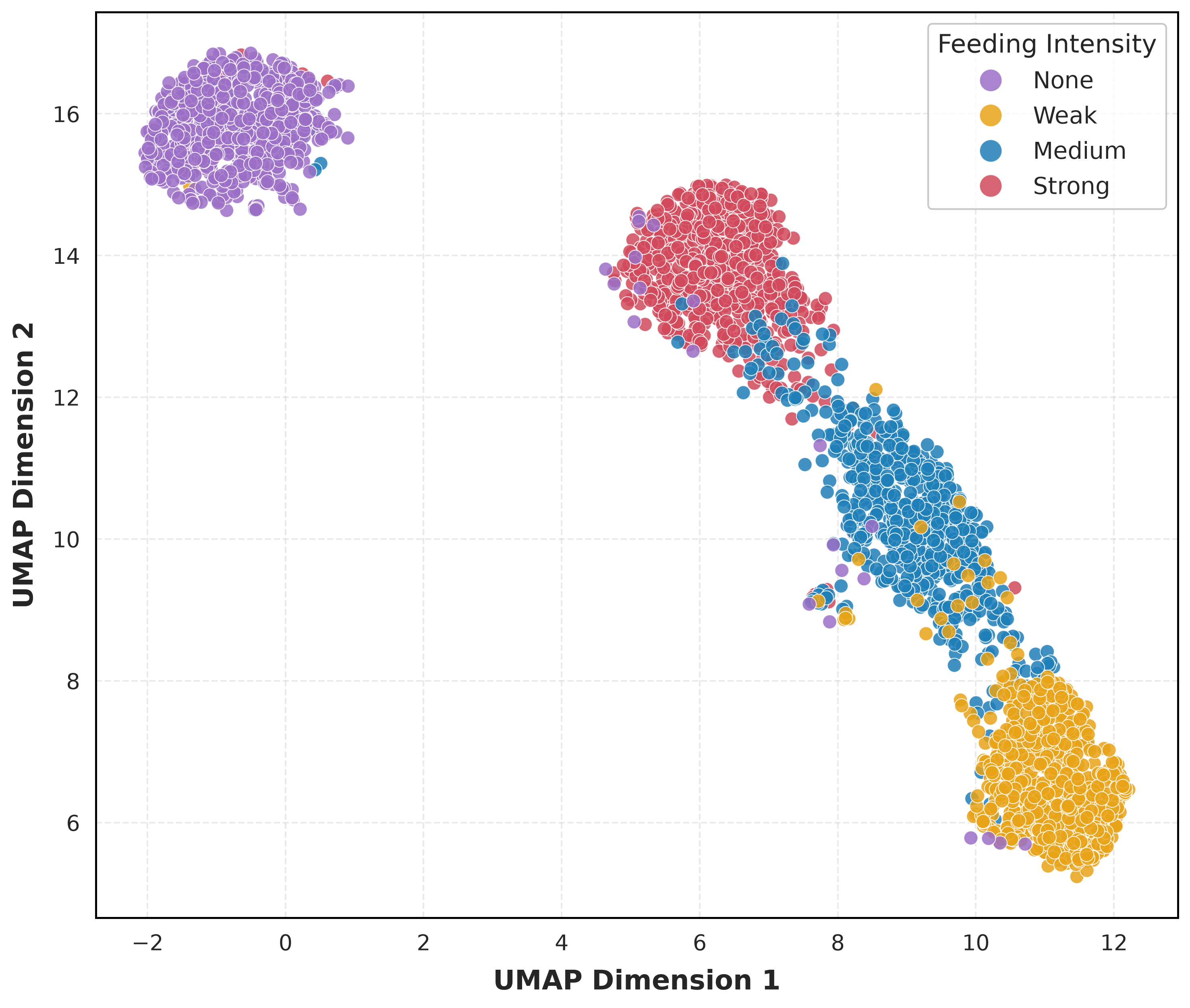}
        \caption{Visual modality}
        \label{fig:umap_visual}
    \end{subfigure}

    \vspace{0.3cm}

    \begin{subfigure}[b]{0.48\textwidth}
        \centering
        \includegraphics[width=\textwidth]{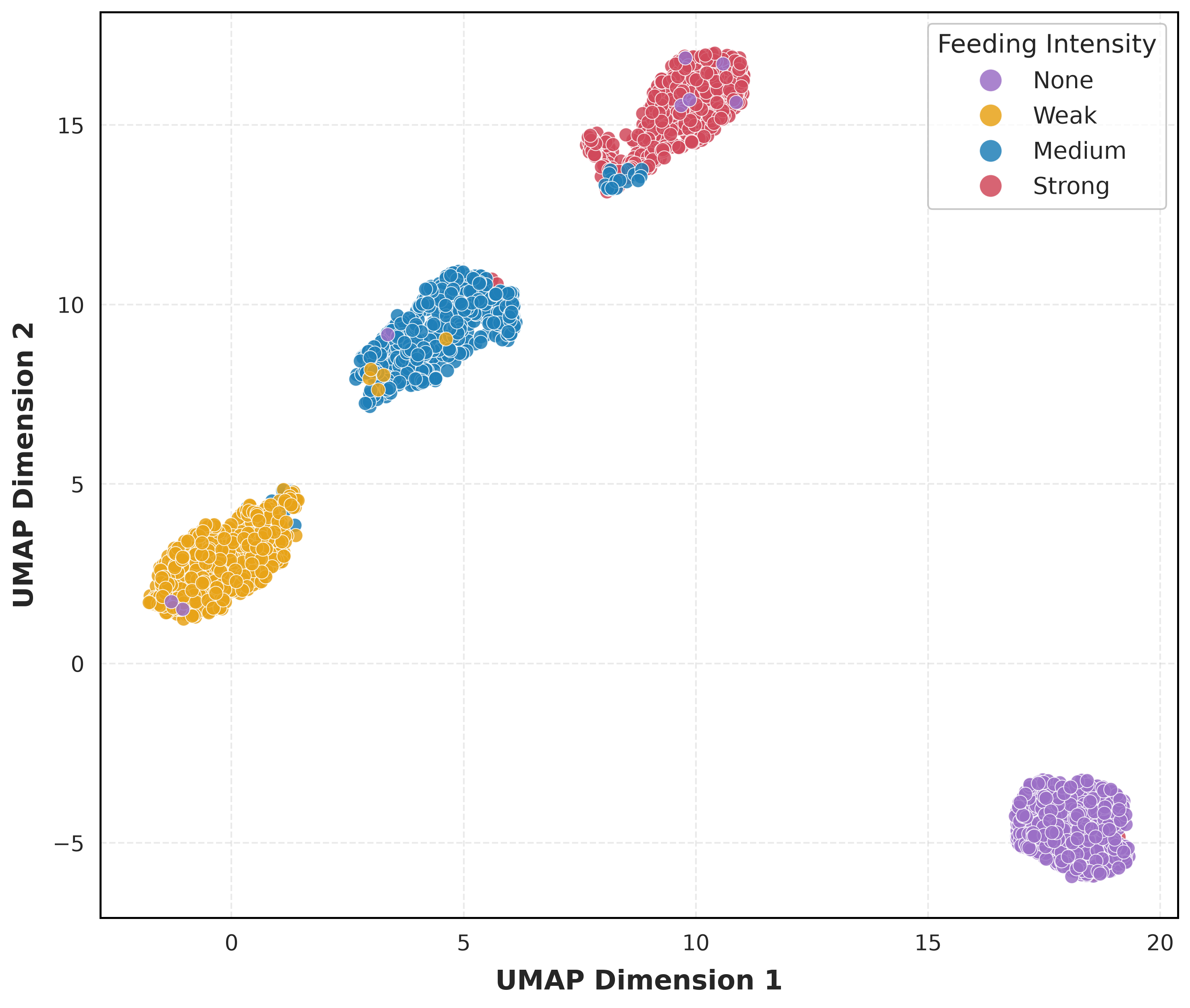}
        \caption{Multimodal framework}
        \label{fig:umap_multimodal}
    \end{subfigure}

   \caption{UMAP visualizations of the learned feature representations from (a) the acoustic-only model, (b) the visual-only model, and (c) the proposed multimodal framework (AVHB-Net).}
    \label{fig:umap}
\end{figure}

Figure~\ref{fig:umap} presents UMAP~\citep{McInnes2020} projections of the learned feature representations on the test set for the acoustic-only model, the visual-only model, and AVHB-Net. The acoustic embedding (Figure~\ref{fig:umap_audio}) shows a relatively compact and well-separated None cluster, whereas the three feeding classes form a largely continuous distribution. In particular, Medium overlaps with both Weak and Strong, indicating limited separation between adjacent feeding intensity levels.

The visual embedding (Figure~\ref{fig:umap_visual}) exhibits clearer class organization, with more distinct clusters than the acoustic embedding. However, partial overlap remains among Weak, Medium, and Strong, suggesting that visual features alone do not fully resolve the ambiguity between adjacent feeding intensities.

In contrast, the AVHB-Net embedding (Figure~\ref{fig:umap_multimodal}) exhibits four more compact and distinguishable clusters, with reduced overlap among the feeding intensity classes. This suggests that integrating acoustic and visual information produces more discriminative feature representations, particularly for distinguishing adjacent feeding intensity levels. These observations are consistent with the class-wise improvements shown in the confusion matrix analysis (Section~\ref{sec:confusion}).

The UMAP visualizations provide qualitative evidence that AVHB-Net learns a more discriminative feature representation than either unimodal model.

\subsection{Deployment}

AVHB-Net was deployed on an NVIDIA Jetson Orin Nano to evaluate its performance on embedded hardware. For each cross-validation fold, the trained model was converted into a TensorRT engine using FP32 precision and evaluated on the corresponding held-out test samples.

Table~\ref{tab:jetson_deployment} summarizes the deployment results across the five folds. The deployed AVHB-Net achieves an accuracy of 96.14 $\pm$ 0.26\%, a precision of 96.21 $\pm$ 0.27\%, a recall of 96.24 $\pm$ 0.23\%, and an F1-score of 96.22 $\pm$ 0.25\%. Compared with the offline cross-validation results in Table~\ref{tab:proposed_framework_results}, these metrics decrease by 0.60--0.67 percentage points (pp). Nevertheless, all four metrics remain above 96\%. The serialized TensorRT engine occupies 22.53~MB.

\begin{table}[H]
\centering
\caption{Classification performance and on-device efficiency of AVHB-Net deployed with TensorRT on an NVIDIA Jetson Orin Nano.}
\label{tab:jetson_deployment}
\footnotesize
\renewcommand{\arraystretch}{1.2}
\setlength{\tabcolsep}{5pt}
\resizebox{\textwidth}{!}{
\begin{tabular}{|c|c|c|c|c|c|c|}
\hline
\textbf{Accuracy (\%)} &
\textbf{Precision (\%)} &
\textbf{Recall (\%)} &
\textbf{F1-score (\%)} &
\textbf{Preprocessing time (ms)} &
\textbf{Inference time (ms)} &
\textbf{Model size (MB)} \\ \hline

96.14 $\pm$ 0.26 &
96.21 $\pm$ 0.27 &
96.24 $\pm$ 0.23 &
96.22 $\pm$ 0.25 &
12.05 &
3.47 &
22.53 \\ \hline

\end{tabular}
}
\end{table}

To evaluate processing latency under continuous operation, the 2-s test samples from each fold were concatenated into an approximately 10-minute audio-video stream and played back on the device. For each 2-s window, GPU-based preprocessing extracts the video frames and audio signal, applies TKEO-guided adaptive pre-emphasis to the audio at its native sampling rate of 256~kHz, computes the STFT spectral profile, and converts both modalities into normalized tensors. Gradient-based motion components are computed within the network and are therefore included in TensorRT inference. The average preprocessing and inference times are 12.05~ms and 3.47~ms per window, respectively, yielding an end-to-end latency of approximately 15.5~ms. This latency represents less than 1\% of the 2-s observation window, indicating that the device can process each window well within its observation interval.

\begin{figure}[H]
\centering
\includegraphics[width=\textwidth]{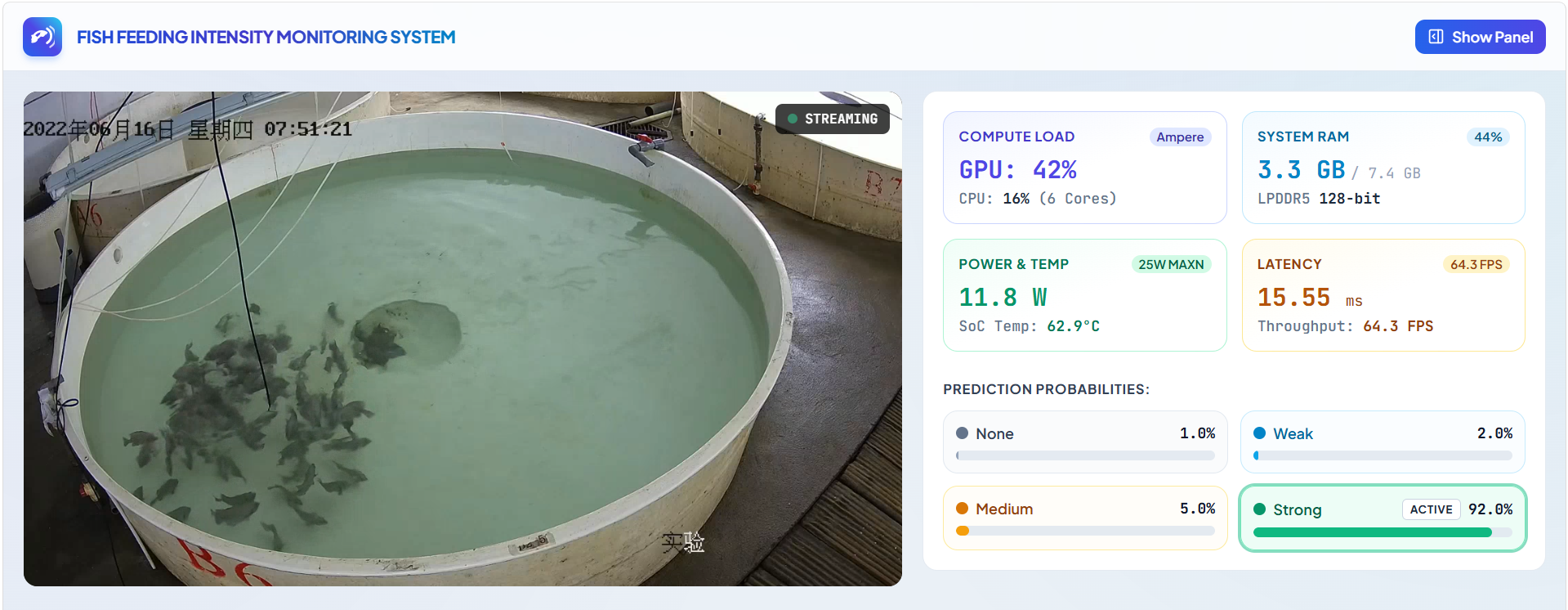}
\caption{User interface of the AVHB-Net deployment on the NVIDIA Jetson Orin Nano.}
\label{fig:jetson_ui}
\end{figure}

Figure~\ref{fig:jetson_ui} shows the monitoring interface developed for on-site deployment. It displays the live video stream, device status metrics (GPU and CPU utilization, memory usage, power consumption, and SoC temperature), and pipeline performance indicators, including end-to-end latency and throughput. The predicted probabilities for the four feeding intensity classes are also displayed, with the highest-probability class highlighted as the current prediction. This interface provides simultaneous monitoring of feeding intensity and device operation.

\subsection{Comparison with existing methods}

Table~\ref{tab:methods_comparison} compares AVHB-Net with existing methods evaluated on the AV-FFIA dataset in terms of classification accuracy, model complexity, dataset coverage, and evaluation protocol.
Among the methods evaluated on the full dataset, AVHB-Net achieves the highest reported accuracy of 96.79 $\pm$ 0.42\% under five-fold cross-validation. U-FFIA~\citep{Cui2025}, a unified Transformer supporting audio, visual, and audio-visual inputs, and ACAF-Net~\citep{Li2025}, which employs bilinear pooling and reliability-based modality weighting, report accuracies of 90.70\% and 95.40\%, respectively. AVHB-Net exceeds these results by 6.09 and 1.39 percentage points (pp), while using 75.09\% and 54.36\% fewer parameters, respectively. Its computational cost is also lower than that of U-FFIA (1.701 versus 15.488 GFLOPs), while ACAF-Net does not report GFLOPs.

\begin{table}[H]
\centering
\caption{Comparison of classification performance and computational complexity of AVHB-Net and existing approaches evaluated on the AV-FFIA dataset.}
\label{tab:methods_comparison}
\footnotesize
\renewcommand{\arraystretch}{1.3}
\setlength{\tabcolsep}{8pt}
\resizebox{\textwidth}{!}{
\begin{tabular}{|l|c|c|c|c|c|}
\hline
\textbf{Method}
& \textbf{Accuracy (\%)}
& \textbf{Params (M)}
& \textbf{GFLOPs}
& \textbf{Dataset scope}
& \textbf{Evaluation protocol} \\
\hline

U-FFIA~\citep{Cui2025}
& 90.70
& 21.626
& 15.488
& Full dataset
& Holdout (8:1:1, 1 run) \\
\hline

ACAF-Net~\citep{Li2025}
& 95.40
& 11.80
& --
& Full dataset
& Holdout (8:1:1, 5 runs) \\
\hline

LDMF~\citep{Sha2026}
& 98.22
& 7.10
& 6.80
& 6,016 samples (Filtered)
& Holdout (8:1:1, 1 run) \\
\hline

HMKD~\citep{Du2026}
& 97.47 $\pm$ 0.61
& 6.33
& 12.51
& 26,843 samples (Filtered)
& Holdout (8:1:1, 3 runs) \\
\hline

HMMF-Net~\citep{Hoang2026}
& 96.77 $\pm$ 0.27
& 3.987
& 1.002
& Full dataset
& Cross-validation (5-fold) \\
\hline

\textbf{Proposed framework}
& \textbf{96.79 $\pm$ 0.42}
& \textbf{5.386}
& \textbf{1.701}
& \textbf{Full dataset}
& \textbf{Cross-validation (5-fold)} \\
\hline

\end{tabular}
}

\end{table}

LDMF~\citep{Sha2026} and HMKD~\citep{Du2026} report higher accuracies of 98.22\% and 97.47 $\pm$ 0.61\%, respectively. However, their evaluations use different data subsets and protocols. LDMF retains 6,016 one-second samples after excluding samples affected by severe light pollution or environmental noise, while HMKD uses 26,843 samples and reports the average over three runs with different random seeds. Therefore, their results are not directly comparable with the five-fold cross-validation results obtained on the complete dataset in this study. In terms of model complexity, AVHB-Net requires 74.99\% and 86.40\% fewer GFLOPs than LDMF and HMKD, respectively, and has 24.14\% and 14.91\% fewer parameters.

A more direct comparison can be made with our previous HMMF-Net~\citep{Hoang2026}, which was also evaluated on the full AV-FFIA dataset using five-fold cross-validation. The two models achieve comparable accuracy, with 96.79 $\pm$ 0.42\% for AVHB-Net and 96.77 $\pm$ 0.27\% for HMMF-Net, corresponding to a difference of only 0.02~pp. HMMF-Net has a smaller model, with 3.987~M parameters and 1.002~GFLOPs, compared with 5.386~M parameters and 1.701~GFLOPs for AVHB-Net. Architecturally, HMMF-Net facilitates cross-modal information exchange through compact messenger tokens at four intermediate stages. AVHB-Net instead combines modality embeddings through element-wise addition and uses hierarchical boundary heads with visual tie-breakers to refine adjacent-class discrimination.

On the Jetson Orin Nano, AVHB-Net achieves a TensorRT inference time of 3.47~ms per 2-s sample, compared with 11.54~ms for HMMF-Net. Although its preprocessing time is longer (12.05 versus 7.78~ms), AVHB-Net achieves a lower total processing time of 15.52~ms, compared with 19.32~ms for HMMF-Net. These results indicate that AVHB-Net offers comparable classification accuracy to our previous model, with lower on-device processing latency, at the cost of increased model complexity.

\section{Conclusion}\label{sec:conclusion}

This study proposed AVHB-Net, an audio-visual framework for fish feeding intensity assessment, with a focus on distinguishing adjacent feeding intensity classes. The framework uses TKEO-guided STFT acoustic features with an MLP classifier, a motion-aware visual branch, and a hierarchical classification head with confidence-weighted visual tie-breakers. Under 5-fold cross-validation on the complete AV-FFIA dataset, AVHB-Net achieved an accuracy of 96.79 $\pm$ 0.42\% and an F1-score of 96.86 $\pm$ 0.39\%, with 5.386~M parameters and 1.701~GFLOPs, reducing classification errors by 46.3\% and 66.5\% compared with the visual-only and acoustic-only models, respectively. Deployment on an NVIDIA Jetson Orin Nano yielded an accuracy of 96.14 $\pm$ 0.26\% and an end-to-end latency of approximately 15.5~ms per 2-s clip. Despite these results, the evaluation was limited to a single species (\textit{Oplegnathus punctatus}) in an indoor recirculating aquaculture system. Furthermore, the released AV-FFIA dataset does not provide source videos or recording-session identifiers, preventing video-level data partitioning and leaving potential overlap between clips across folds unresolved. Future work will investigate cross-species generalization, evaluate the framework using continuous recordings with video- or session-level partitioning, and validate its performance in diverse aquaculture environments.

\section*{Funding:} This research received no funding.

\section*{Data and code availability:} The source code is available at \href{https://github.com/manhmitcf/Multimodal_AVHB_Net.git}{GitHub Repository}.

\section*{Author contribution:}

    \textbf{Van-Manh Tran}: Writing - review \& editing, Writing - original draft, Data curation, Methodology, Validation, Software, Investigation. \textbf{Phi-Hung Hoang}: Writing - review \& editing, Writing - original draft, Data curation, Visualization, Validation, Software, Investigation. \textbf{Nam-Thuan Trinh}: Writing - review \& editing, Writing - original draft, Data curation, Validation, Software, Investigation. \textbf{Thi-Thu-Hong Phan}: Conceptualization, Methodology, Supervision, Validation, Writing - original draft, Writing - review \& editing.

\section*{Declaration of interests:}
 
The authors declare that they have no known competing financial interests or personal relationships that could have appeared to influence the work reported in this paper.

\section*{Declaration of generative AI and AI-Assisted technologies in the writing process:}

During the preparation of this manuscript, Grammarly and generative large language models were employed to improve grammar and refine wording for clarity. The authors subsequently reviewed and revised the content as necessary and take full responsibility for the final version of the manuscript.

\bibliographystyle{elsarticle-num} 
\bibliography{refs}

\end{document}